%% file: main.tex
\documentclass[aps,prl,reprint,amsmath,amssymb,floatfix,superscriptaddress]{revtex4-2}
\usepackage[T1]{fontenc}
\usepackage{graphicx,bm,xcolor}
\usepackage{braket}
\usepackage{docmute,bibunits,float,etoolbox}
\usepackage[colorlinks=true,allcolors=blue]{hyperref}
\graphicspath{{figures/}}
\begin{document}
\title{Anyon Hofstadter butterfly}

\author{Miguel Gonçalves}
\affiliation{Princeton Center for Theoretical Science, Princeton University, Princeton NJ 08544, USA}

\author{Minxuan Wang}
\affiliation{Department of Physics, Princeton University, Princeton, New Jersey 08544, USA}

\author{Takamori Park}
\affiliation{Princeton Center for Theoretical Science, Princeton University, Princeton NJ 08544, USA}

\author{Zhenyu Xiao}
\affiliation{Princeton Quantum Initiative, Princeton University, Princeton, New Jersey 08544, USA}
\affiliation{Princeton Center for Theoretical Science, Princeton University, Princeton NJ 08544, USA}

\begin{abstract}
We show that a Laughlin quasihole in a weak periodic potential can exhibit a Hofstadter butterfly spectrum and a multifractal charge distribution. For a charge $e/D$ and irrational  $\alpha$ electronic flux quanta per unit cell of the periodic modulation, the effective quasihole Hamiltonian corresponds to $D$ decoupled Harper Hamiltonians with effective flux $D/\alpha$ that can each exhibit a Hofstadter fractal spectrum with  multifractal eigenstates. We show that in such a regime, weakly trapping the quasihole reveals its multifractal structure in its real-space charge distribution. These \textit{multifractal anyons} can be probed through their binding energy and localization length dependence on the trap depth, both of which follow power laws with known exponents, whereas binding is exponentially weak for a rational flux $\alpha$. Such measurements are now within reach in tunable quantum Hall dots, where the trapping of a single anyon was recently demonstrated.
\end{abstract}
\maketitle

\begin{figure*}[t]
\centering
\includegraphics[width=\textwidth]{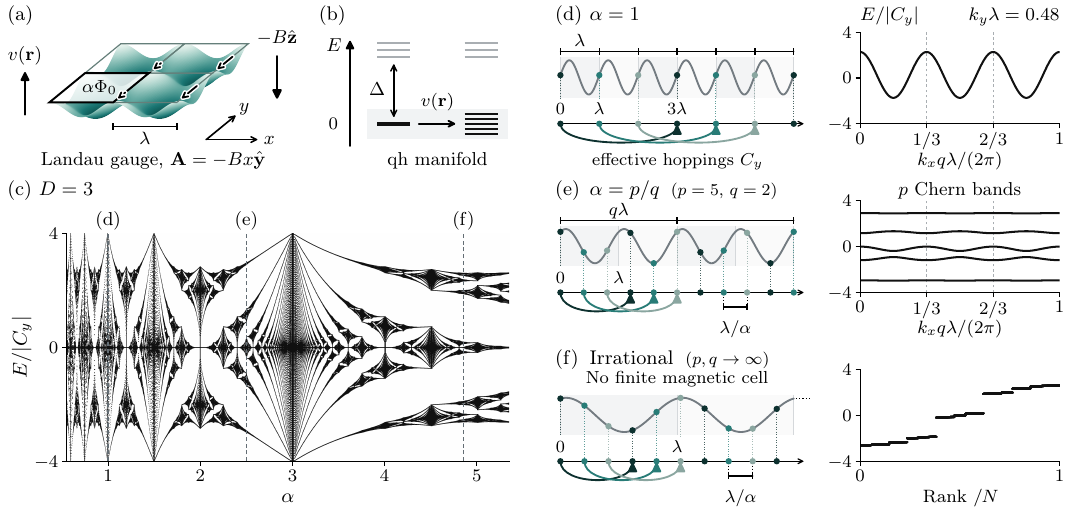}
\caption{\textbf{Anyon Hofstadter butterfly under a weak periodic potential.}
(a) Periodic scalar modulation of period $\lambda$ acting on a Laughlin liquid in a uniform magnetic field, with $\alpha$ electronic flux quanta per modulation cell.
(b) The splitting of the quasihole states is small compared with the gap $\Delta$ to other excitations.
(c) Quasihole Hofstadter spectrum for charge $e/3$ and equal projected amplitudes $C_x=C_y$, in units of $|C_y|$.
(d--f) Guiding centers (left) and spectra (right) at fixed transverse momentum $k_y\lambda=0.48$ for the fluxes marked by dashed lines in (c).
The $x$ harmonic sets the onsite energies (gray curve) at guiding centers (dots) spaced by $\lambda/\alpha$. The $y$ harmonic induces hops of $3\lambda/\alpha$ (arrows), forming three interleaved chains.
The single band at $\alpha=1$ (d) and the five bands at $\alpha=5/2$ (e) repeat three times as $k_x$ spans the magnetic Brillouin zone. Panel (f) shows the ordered energies at the rational approximant $\alpha=6155/1268\approx3\varphi$, where $\varphi$ is the golden ratio.}
\label{fig:butterfly}
\end{figure*}

\paragraph{Introduction.}
Anyon quasiparticles obey exchange statistics different from those of bosons and fermions. In fractional quantum Hall (FQH) liquids, they carry fractional electric charge~\cite{Laughlin1983,Arovas1984}. The paradigmatic realization of such quasiparticles occurs in Landau levels, where they exhibit a flat energy dispersion, enforced by continuous magnetic translation symmetry~\cite{Haldane1985}. Their properties can be further enriched once this continuous symmetry is broken down to discrete translations~\cite{Wen2002,Cheng2016,BultinckCheng2018,ShiSenthil2025,Nosov2026}, which is the case in fractional Chern insulators (FCIs), the lattice analogues of FQH liquids~\cite{Tang2011,Sun2011,Neupert2011,Sheng2011,Regnault2011,Parameswaran2013,BergholtzLiu2013,WuZoology2012,WuWannier2012,BernevigHallChern2025}.

Moir\'e materials provide rich and tunable platforms for exploring these excitations. FCIs have been observed in graphene moir\'e heterostructures~\cite{Spanton2018,Xie2021,Xie2025,Aronson2025}, with their remarkable zero magnetic field realization being recently observed in twisted MoTe$_2$~\cite{Cai2023,Zeng2023,Park2023Transport,Xu2023Transport,ParkDissipationless2025} and rhombohedral graphene~\cite{Lu2024,Xie2025}. Recent experimental advances have enabled imaging of bulk and edge states in moir\'e FCIs~\cite{Ji2024,Redekop2024} and optical detection of fractionally charged excitations~\cite{LiAnyonTrions2026}. 

The interplay between band geometry and interactions jointly determine the fractional phases in moiré systems~\cite{Devakul2021,Abouelkomsan2020,Dong2024Graphene,DongSenthil2024,MoireFCI2024I,MoireFCI2024II,MoireFCI2025III,MoireFCI2025IV}. They also shape their quasiparticle excitations~\cite{LiuRepellin2013,Liu2015,Jaworowski2019}: recent calculations have revealed anyon bands with significant dispersion in moir\'e FCIs~\cite{PichlerSpectral2025,Goncalves2026,LiuQuasiparticles2025,Yan2026,Iyer2026} and proposed nonuniform quantum geometry as playing a crucial role in its origin~\cite{Roy2014,WangExactLL2021,Schleith2026,Yan2026}. Recently, the case of multiple dispersive anyon bands that themselves have a non-zero Chern number has been explored~\cite{Xiao2026,Sarkar2026,Pu2026}. Ideal Chern bands admitting an Aharonov–Casher representation map onto the lowest Landau level (LLL) in an inhomogeneous effective magnetic field~\cite{Ledwith2020,WangExactLL2021,Ledwith2022,DongMagnetic2022,Estienne2023,LedwithVortexability2023,Gao2023,Shi2024,MoralesDuran2024}. In these bands, interactions can give anyons a dispersion even when the electron band remains exactly flat ~\cite{Schleith2026,Yan2026,Iyer2026}.
Anyon kinetic energy can influence the phases reached upon doping the fractional state, including proposed anyon-mediated superconductors~\cite{Laughlin1988,Fetter1989,LeeFisher1989,WenZee1990,ShiSenthil2025,Divic2025,ZhangHolon2025,Nosov2026,Pichler2026,Lotric2026}. 

Periodically modulated FQH liquids offer yet another controlled platform for studying dispersive anyons, through either scalar potentials~\cite{PhysRevLett.49.405,KolRead1993} or magnetic modulations~\cite{Yan2026,Xiao2026}. Scalar modulations have been experimentally realized using artificial lateral superlattices~\cite{Kang1993,Smet1998,Endo2010Stripe,Kamburov2012,Mueed2015}, optically induced density patterns~\cite{Smet1999,Jobst2000}, and Coulomb coupling to a Wigner crystal in a neighbouring layer~\cite{Deng2016,Jo2018}. Experimental access to FQH quasiparticles has advanced through measurements of fractional statistics in interferometry~\cite{Nakamura2020,Werkmeister2025,Ghosh2025,Samuelson2026} and current correlations in anyon colliders~\cite{Bartolomei2020,Glidic2023,Ruelle2023}, alongside local charge sensing~\cite{Martin2004,Venkatachalam2011}, tunnelling spectroscopy~\cite{Hu2025,Park2026,Deng2026}, and controlled trapping of individual anyons~\cite{Valentini2026}.

The magnetic flux per modulation cell provides another axis for exploring anyon quasiparticles with distinct properties. At irrational flux in units of $h/e$, there is no finite magnetic unit cell, even though the applied modulation is periodic. For electrons, the resulting hierarchy of energy scales can produce the well-known Hofstadter butterfly~\cite{Harper1955,Rauh1974,Hofstadter1976,AvilaJitomirskaya2009}, that has been experimentally observed through transport and spectroscopy measurements~\cite{Albrecht2001,Dean2013,Ponomarenko2013,Hunt2013,Nuckolls2025}. The interesting consequences extend beyond the spectrum: the Harper model with irrational flux can be mapped to the one-dimensional Aubry-André model for a fixed transverse momentum, whose eigenstates can be extended or localized in real-space and multifractal at the critical point separating these two phases~\cite{AubryAndre1980,Jitomirskaya1999,HiramotoKohmoto1992,Piechon1996,Ketzmerick1997}. For the two-dimensional electronic wavefunctions the Aubry-André  extended and localized phases correspond to directional localization in the longitudinal and transverse directions, respectively, while at the critical point the wavefunction is critically delocalized in both directions. More general spatial modulations can enrich the phase diagram through finite critical regions~\cite{JohanssonRiklund1991,Han1994,Avila2017,Wang2020RamanCritical,Goncalves2023CriticalDualities} and energy-dependent transitions between directionally localized and critical states~\cite{SoukoulisEconomou1982,DasSarmaHeXie1988,BiddleDasSarma2010,GaneshanPixleyDasSarma2015,GoncalvesHidden2022,Liu2022Anomalous,Wang2022Coexisting,Zhou2023ExactCritical,RG_paper}. While these single-particle phenomena have been extensively explored, much less is known about the nature of fractionalized excitations at irrational flux. In particular, given that anyon quasiparticles can have their own band structures, a natural question is whether they can themselves also form Hofstadter butterflies and acquire non-trivial localization properties under irrational magnetic flux.

To address this question, we derive the effective Hamiltonian of a single Laughlin quasihole by projecting weak periodic scalar [Fig.~\ref{fig:butterfly}(a)] and magnetic modulations onto the degenerate quasihole states of the uniform Laughlin liquid [Fig.~\ref{fig:butterfly}(b)]. At irrational flux $\alpha$, for a quasihole with charge $e/D$, with odd $D$, the effective Hamiltonian in the Landau gauge corresponds to $D$ decoupled Aubry-Andr\'e-Harper chains, each with an effective flux $D/\alpha$. As a consequence, the quasihole spectrum can form a Hofstadter butterfly [Fig.~\ref{fig:butterfly}(c)] and its fractional charge can become directionally localized or critically extended/multifractal. These different types of anyons can be probed in tunable quantum Hall dots, where individual anyons have recently been trapped~\cite{Valentini2026}. In particular, the trapping gap and localization length of directionally localized or multifractal anyons follow power laws with trap depth, in sharp contrast to exponentially weak binding at rational flux.

\begin{figure*}[t]
\centering
\includegraphics[width=\textwidth]{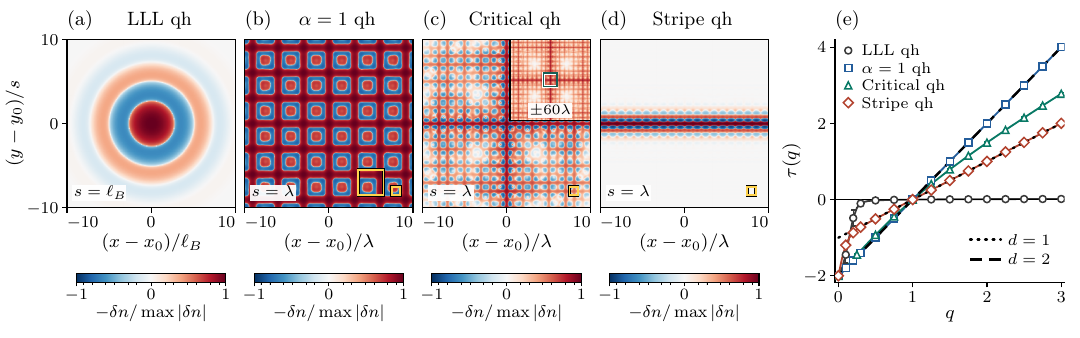}
\caption{\textbf{Spatial charge distribution of a dispersive quasihole.}
(a--d) Charge distributions for the unmodulated LLL, $\alpha=1$, critical and $x$-stripe quasiholes. We project a localized Laughlin quasihole of the uniform LLL onto the ground states of $H_{\rm qh}$ [Eq.~\eqref{eq:filtered-preparation}]. These maps use tori containing $281\times281$ modulation cells. The critical and stripe cases use $\alpha=1364/281\approx3\varphi$, with $C_x/C_y=1$ and $1/2$, respectively.
Colors show $-\delta n/\max|\delta n|$ on a nonlinear scale, normalized separately in each displayed window. Distances are measured from the quasihole center, in units of $s=\ell_B$ in (a) and $s=\lambda$ in (b--d). The small yellow squares mark one modulation cell. The larger square in (b) has side $3\lambda$. The inset in (c) shows the critical charge distribution over a larger region.
(e) Scaling exponents $\tau(q)$ obtained by integrating $|\delta n|$ over boxes. The nonlinear spectrum of the critical quasihole contrasts with the one- and two-dimensional extended distributions, $\tau(q)=q-1$ (dotted) and $2(q-1)$ (dashed). The solid horizontal line gives $\tau(q)=0$ for a localized distribution. The LLL, $\alpha=1$ and stripe curves use box fits on the $1268\times1268$ torus. For the critical quasihole, the slope at fixed size depends on the range of box sizes. We fit the size dependence at $b=\lambda$, with error bars showing the change upon omitting the smallest size (see SM).}
\label{fig:density}
\end{figure*}

\paragraph{Effective quasihole Hamiltonian.}
We use the Laughlin parent Hamiltonian for $N_e$ electrons of charge $-e$ at positions $\mathbf r_j$ in the lowest Landau level of a uniform field $-B\hat{\mathbf z}$ ($B>0$).
At filling $\nu=1/D$ ($D=1,3,5,\ldots$)~\footnote{Our derivation easily extends to Jain fillings $\nu=r/D$,
with $D=2sr+1$ and $r,s$ positive integers, provided that
the $N_\phi$-fold degenerate quasihole manifold remains isolated. On the torus, a single quasihole of charge $e/D$ requires $rN_\phi=DN_e+1$. Thus $DN_e\equiv-1\pmod{N_\phi}$ and the Harper frequency remains $D/\alpha$. For two-body interactions in the LLL, particle-hole conjugation maps the quasihole to a quasielectron at $1-\nu$ and reverses the sign of the scalar potential.}, adding one flux quantum creates a quasihole of charge $e/D$~\cite{Laughlin1983}.
Magnetic translation symmetry makes the quasihole states degenerate~\cite{Haldane1985,HaldaneRezayi1985}.
On a rectangular torus of sides $L_x,L_y$ with $N_\phi=DN_e+1$ flux quanta, there are $N_\phi$ such states~\cite{BernevigRegnault2012,Zeybek2022}.
In Landau gauge $\mathbf A_0=-Bx\,\hat{\mathbf y}$, we label them $|K_y\rangle$ by the total electron momentum $\hbar K_y$ along $y$, with $K_y$ defined modulo $2\pi N_\phi/L_y$.

We treat a periodic scalar potential [Fig.~\ref{fig:butterfly}(a)] or a magnetic modulation to first order, assuming that the induced energy scales are well below the gap $\Delta$ to other excitations [Fig.~\ref{fig:butterfly}(b)].
For a zero-mean scalar potential $v(\mathbf r)=\sum_{\mathbf G\ne0}v_{\mathbf G}e^{i\mathbf G\cdot\mathbf r}$, we define the density harmonics $\rho_{\mathbf G}=\sum_j e^{i\mathbf G\cdot\mathbf r_j}$ at reciprocal lattice vectors $\mathbf G$.

In Landau gauge, the $x$ coordinate of the quasihole guiding center is $X=-D\ell_B^2K_y\bmod L_x$, where $\ell_B=\sqrt{\hbar/(eB)}$ is the magnetic length [see Supplemental Material (SM)].
Since $\rho_{\mathbf G}$ transfers momentum $\hbar G_y$ along $y$, its projection onto the quasihole manifold displaces the guiding center by $-D\ell_B^2G_y$ along $x$.
The magnetic translation $U_{\mathbf d}$ shifts all electrons, and hence the quasihole, by $\mathbf d$.
For $\mathbf d_{\mathbf G}=D\ell_B^2\hat{\mathbf z}\times\mathbf G$, $\rho_{\mathbf G}$ and $U_{\mathbf d_{\mathbf G}}$ acquire the same phase under magnetic translations~\cite{Xiao2026}.
Let $P$ project onto the quasihole manifold. Since $U_{\mathbf d_{\mathbf G}}^\dagger\rho_{\mathbf G}$ commutes with all magnetic translations, its projection is proportional to $P$ (see SM). Hence
\begin{equation}
 \begin{aligned}
 P\rho_{\mathbf G}P&=f(\mathbf G)\,P U_{\mathbf d_{\mathbf G}}P,\\
 f(\mathbf G)&=\langle K_y|U_{\mathbf d_{\mathbf G}}^\dagger\rho_{\mathbf G}|K_y\rangle,
 \end{aligned}
 \label{eq:density-form-factor}
\end{equation}
where the form factor $f(\mathbf G)$ is independent of $K_y$.
The effective quasihole Hamiltonian is thus
\begin{equation}
 H_{\rm qh}=P\sum_{\mathbf G\ne0}C_{\mathbf G}U_{\mathbf d_{\mathbf G}}P,\quad
 C_{\mathbf G}=v_{\mathbf G}f(\mathbf G).
 \label{eq:projected-hamiltonian}
\end{equation}
In the presence of a weak long-range interaction, a periodic magnetic modulation changes only $C_{\mathbf G}$ to first order in the magnetic modulation (see End Matter).

\paragraph{Quasihole Hofstadter spectrum.}
In a uniform field $B$, we take $D=3$ and the fermionic $V_1$ pseudopotential.
The scalar modulation \mbox{$v(x,y)=V_x\cos(Gx)+V_y\cos(Gy)$} has lattice constant $\lambda=2\pi/G$ and projected amplitudes
\begin{equation}
 C_\mu\equiv C_{\mathbf G_\mu}=\tfrac12 V_\mu f(\mathbf G_\mu),\quad
 \mathbf G_\mu=G\hat{\mathbf e}_\mu,\quad \mu=x,y.
 \label{eq:axial-couplings}
\end{equation}
In an isotropic liquid the two form factors coincide. The two harmonics generate quasihole translations along perpendicular directions, $\mathbf d_{\mathbf G_x}=d\hat{\mathbf y}$ and $\mathbf d_{\mathbf G_y}=-d\hat{\mathbf x}$, with
\begin{equation}
 d=D\ell_B^2G=D\frac{\lambda}{\alpha},
 \label{eq:center-spacing}
\end{equation}
where $\alpha=B\lambda^2/(h/e)$ is the magnetic flux per modulation cell in units of $h/e$.
In the $|K_y\rangle$ basis, $U_{\mathbf d_{\mathbf G_x}}$ gives a phase $e^{-idK_y}=e^{iGX}$, while $U_{\mathbf d_{\mathbf G_y}}$ shifts $K_y$ to $K_y+G$ (see SM).
For real $C_x,C_y$, Eq.~\eqref{eq:projected-hamiltonian} then gives
\begin{equation}
 \begin{aligned}
 (H_{\rm qh})_{K_y',K_y}={}&2C_x\cos(GX)\,\delta_{K_y',K_y}\\
 &+C_y(\delta_{K_y',K_y+G}+\delta_{K_y',K_y-G}).
 \end{aligned}
 \label{eq:axial-actions}
\end{equation}
Each hopping $K_y\to K_y\pm G$ preserves the transverse crystal momentum $k_y=K_y\bmod G$.
For $\alpha=p/q$, with $p$ and $q$ coprime, a magnetic unit cell of size $q\lambda\times\lambda$ encloses $q\alpha=p$ flux quanta.
A torus spanning one magnetic period along $x$ ($L_x=q\lambda$) contains $L_y/\lambda$ such cells and hence $N_\phi=pL_y/\lambda$ flux quanta.
Since $K_y$ is then defined modulo $2\pi N_\phi/L_y=pG$, there are just $p$ distinct momenta at fixed $k_y$, namely \mbox{$K_y=k_y,k_y+G,\ldots,k_y+(p-1)G$}.
The corresponding $p$ guiding centers are equally spaced along $x$ (see SM). We denote the distance between neighboring centers by $\delta X=q\lambda/p=\lambda/\alpha$.
We relabel $|K_y\rangle$ as $|n,k_y\rangle$, with $n$ indexing successive centers $X_n=n\delta X-D\ell_B^2k_y$.

Each hopping connects guiding centers/sites $D$ sites apart ($d=D\delta X$) \mbox{[Fig.~\ref{fig:butterfly}(d--f)]}.
The onsite phase is \mbox{$\theta_n=GX_n=2\pi n/\alpha-dk_y$}.
For an eigenstate $\ket{\psi(k_y)}=\sum_n \psi_n \ket{n,k_y}$ of energy $E$, the amplitudes obey
\begin{equation}
 E\psi_n=C_y(\psi_{n-D}+\psi_{n+D})+2C_x\cos\theta_n\,\psi_n.
 \label{eq:harper}
\end{equation}
At fixed $k_y$, hopping preserves $n\bmod D$, splitting the unwrapped sequence into $D$ independent chains.
Each hopping from $n$ to $n+D$ advances the onsite phase by $2\pi\beta$, where $\beta=D/\alpha=d/\lambda$ is the Harper frequency.

For rational $\alpha=p/q$, the onsite potential is $p$-periodic in $n$. In this case, a longitudinal Bloch momentum $k_x$ is defined by
\begin{equation}
 \psi_{n+p}=e^{ik_xq\lambda}\psi_n.
 \label{eq:bloch-boundary}
\end{equation}
The $p$ orbitals per magnetic cell form a Bloch basis $\ket{n,\mathbf k}$, with $n=0,\ldots,p-1$ and $\mathbf k=(k_x,k_y)$, giving $p$ bands at each $\mathbf k$ (see SM).

On a torus containing an integer number of magnetic unit cells, $N_\phi=DN_e+1$ is a multiple of $p$, so $p$ and $D$ are coprime.
The quasihole thus visits all $p$ orbitals in $p$ forward hoppings, crossing $D$ magnetic cells and accumulating a Bloch phase $e^{iDk_xq\lambda}$.
The spectrum therefore repeats $D$ times across $0\le k_xq\lambda<2\pi$ (see SM).
For $D=3$, $\alpha=3$ and $3/2$ occur only as limits of allowed fluxes [Fig.~\ref{fig:butterfly}(c)].

For irrational $\alpha$, the hopping distance $d$ is incommensurate with the potential period $\lambda$, so the onsite potential along each chain is quasiperiodic~\cite{Harper1955,Paul2024,Xiao2026}.
There is no finite magnetic unit cell and hence no longitudinal Bloch momentum $k_x$.
All $D$ infinite chains have the same spectrum despite their different phase offsets (see SM).

Figure~\ref{fig:butterfly}(c) shows the spectrum at $C_x=C_y$. At $\alpha=1$ the hopping distance is $3\lambda$ and each chain sees a constant onsite energy. Varying $k_x$ and $k_y$ gives a two-dimensional Bloch band. At $\alpha=5/2$ the hopping distance is $6\lambda/5$. Each chain samples five onsite phases before repeating, producing five subbands. For $\beta=1/\varphi$, with $\varphi=(1+\sqrt5)/2$, the chain states are extended for $|C_y|>|C_x|$, localized for the dual anisotropy at generic phase, and critical at $|C_x|=|C_y|$~\cite{AubryAndre1980,Jitomirskaya1999}.

Adding additional contributions with equal diagonal harmonics at $\mathbf G_x\pm\mathbf G_y$ gives an effective extended Aubry--Andr\'e--Harper model, whose analytically known phase diagram includes a finite critical region~\cite{JohanssonRiklund1991,Han1994,LiuGhoshChong2015,Avila2017} (see SM). Higher Fourier harmonics generate longer-range hopping and additional onsite and hopping modulations. They can produce energy-dependent mobility edges in the anyon spectrum, as in generalized quasiperiodic chains~\cite{SoukoulisEconomou1982,DasSarmaHeXie1988,BiddleDasSarma2010,GaneshanPixleyDasSarma2015,Deng2019PowerLaw,Wang2020Mosaic,Yao2019Shallow,GoncalvesHidden2022,RG_paper}. Other generalized quasiperiodic models exhibit extended critical phases and boundaries separating critical states from localized or extended states~\cite{Wang2020RamanCritical,Liu2022Anomalous,Wang2022Coexisting,Zhou2023ExactCritical,Goncalves2023CriticalDualities}. Additional harmonics also arise beyond first order perturbation in the magnetic deformation, while the effective description remains that of a single quasihole as long as its manifold is isolated (see SM). This rich set of phases can be accessed by tuning the effective couplings of the scalar and magnetic modulations. The qualitative physics here discussed should however persist within a given phase.

\begin{figure}[t]
\centering
\includegraphics[width=\columnwidth]{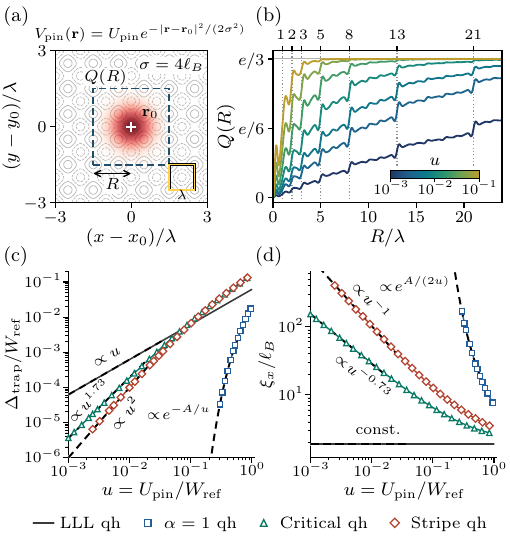}
\caption{\textbf{Probing quasiholes with a local trap.}
(a) A Gaussian local electron potential of width $\sigma=4\ell_B$, that traps the quasihole. The dashed square of half-side $R$ defines the region used to measure the enclosed charge $Q(R)$.
(b)  $Q(R)$ for the critical quasihole and different trap depths. Vertical lines mark Fibonacci values of $R/\lambda$, where the larger charge jumps occur.
(c,d) Excitation gap $\Delta_{\rm trap}$ above the three nearly degenerate quasihole states bound to the trap and directional spread $\xi_x$ of their charge distribution [Eq.~\eqref{eq:directional-width}], for the four types of quasihole. The stripe quasihole is extended along the $x$ direction. Panel (b) uses $281\times281$ modulation cells, while (c,d) combine results for $281\times281$ and $1268\times1268$ cells. The corresponding Harper approximants are $\alpha=1364/281$ and $6155/1268$.
The dimensionless trap depth is $u=U_{\rm pin}/W_{\rm ref}$, where $W_{\rm ref}$ is the bandwidth of the corresponding unpinned quasihole spectrum. For the dispersionless LLL quasihole, we use the $\alpha=1$ bandwidth as a fixed reference energy. Dashed lines show the weak-trap predictions discussed in the text.}
\label{fig:pin}
\end{figure}

\paragraph{Real-space charge distribution.}
Magnetic translations by $\lambda$ along either axis commute with $H_{\rm qh}$. The charge density averaged over all ground states of $H_{\rm qh}$ therefore has period $\lambda$ in both directions. A weak local perturbation can lift these degeneracies and reveal the spatial distribution of the quasihole. To characterize this spatial structure, we project a localized Laughlin quasihole of the uniform LLL onto the ground-state subspace of $H_{\rm qh}$. We define $\rho_{\rm loc}$ as the equal mixture of the three Laughlin quasihole states localized at $\mathbf r_0=(\lambda/2,\lambda/2)$ in the uniform LLL. Denoting the ground-state projector by $P_0$ (see End Matter), the normalized projection is
\begin{equation}
 \rho_{\rm filt}=\frac{P_0\rho_{\rm loc}P_0}{\mathrm{Tr}(P_0\rho_{\rm loc})}.
 \label{eq:filtered-preparation}
\end{equation}

We compute the quasihole density $\delta n(\mathbf r)=\mathrm{Tr}[\rho_{\rm filt}\hat n(\mathbf r)]-\bar n$, where $\hat n(\mathbf r)$ is the electron density operator and $\bar n=1/(6\pi\ell_B^2)$ is the uniform density at Laughlin filling $\nu=1/3$. For $\mathbf G\ne0$, Eq.~\eqref{eq:density-form-factor} gives $\langle\rho_{\mathbf G}\rangle=f(\mathbf G)\,\mathrm{Tr}(\rho_{\rm filt}U_{\mathbf d_{\mathbf G}})$, with the form factor $f(\mathbf G)$ computed using exact diagonalization (see SM).

In the flat LLL, the quasihole charge is confined to a region of order $\ell_B$ [Fig.~\ref{fig:density}(a)]. At $\alpha=1$ and $C_x=C_y$, quasihole hopping over $3\lambda$ gives band minima spaced by $2\pi/(3\lambda)$ along each axis. A coherent superposition of states near different minima can therefore produce a $3\lambda$ modulation of the charge density. Figure~\ref{fig:density}(b) shows this pattern on the $281\times281$ torus, where the localized quasihole projects onto four degenerate ground states (see End Matter). This period tripling is absent for a single hole at the same flux, whose band has only one minimum. At the Harper critical point ($C_x=C_y$) with $\alpha=3\varphi$, the quasihole is also distributed over the whole system but over a hierarchy of distances, which is expected for a multifractal distribution [Fig.~\ref{fig:density}(c), inset] as we will verify below. We will refer to these quasiholes as critical quasiholes. For $C_x/C_y<1$, the  charge is localized along $y$ and extensively distributed along $x$ [Fig.~\ref{fig:density}(d)], while for $C_x/C_y>1$, the stripe is rotated by  $90^\circ$. We label these directionally localized quasiholes as $x$-stripe and $y$-stripe quasihole, respectively. Similar directional localization has been observed before for electrons in Landau levels \cite{Paul2024}.

To quantify the spatial scaling of these distributions, we integrate $|\delta n|$ over boxes of side $b$. Given the fraction $\mu_i(b)$ of the total absolute density in box $i$, the partition sums~\cite{EversMirlin2008} scale as $\sum_i\mu_i(b)^q\sim(b/L)^{\tau(q)}$, where $L$ is the side of the torus and $q$ the moment order. Fully extended one- and two-dimensional distributions have $\tau(q)=q-1$ and $2(q-1)$, respectively observed for the stripe and $\alpha=1$ quasiholes. On the other hand, a multifractal distribution exhibits a non-linear $\tau(q)$, which is observed for the critical quasihole. Here the slope at fixed $L$ depends appreciably on the range of box sizes. We therefore fix $b=\lambda$ and vary $L$, obtaining the non-integer fractal dimension $\tau(2)=1.496\pm0.013$. At the same Harper frequency, a single hole and a quasihole have compatible multifractal spectra, even though only the quasihole shows alternating regions of electron deficit and excess (see SM).

\paragraph{Probing different quasiholes with a local trap.}
Impurity-bound states can probe both the fractal nature of electronic Harper and Hofstadter spectra~\cite{Naumis2003,Matsuki2021} and the charge configurations of trapped fractional quantum Hall anyons~\cite{Wagner2026,Park2026}. Remarkably, controlled trapping of single fractionally charged quasiparticles has been recently achieved in quantum Hall dots~\cite{Valentini2026}. Motivated by this experiment, we study how the different types of quasihole respond to a local trapping potential modelling the confinement in the quantum dot. We apply an electron potential $v_{\rm pin}(\mathbf r)=U_{\rm pin}e^{-|\mathbf r-\mathbf r_0|^2/(2\sigma^2)}$, with $\sigma=4\ell_B$ and $U_{\rm pin}>0$ which attracts the quasihole [Fig.~\ref{fig:pin}(a)].
A localized quasihole on the torus has three nearly degenerate states associated with the three topological sectors of the $\nu=1/3$ Laughlin liquid. We obtain these states by diagonalizing $H_{\rm qh}+\sum_j v_{\rm pin}(\mathbf r_j)$ in the $|K_y\rangle$ basis and calculate the charge distribution from their equal mixture (see SM).  We measure the trap depth in units of the bandwidth $W_{\rm ref}$  of the corresponding single-quasihole spectrum, using the dimensionless strength $u=U_{\rm pin}/W_{\rm ref}$. For the dispersionless LLL quasihole, we use a fixed reference energy instead. 

The quasihole binds to the local trap and becomes localized around it. The crucial differences arise from how the binding energy and localization length depend on $u$ for the different types of quasiholes.
Figure~\ref{fig:pin}(b) shows $Q(R)=-e\int_{\square(R)}\delta n(\mathbf r)\,d^2r$, the net charge enclosed within a square of half-side $R$ centered on the trap, for the critical quasihole. For sufficiently large $u$, the quasihole is tightly bound to the trap - a behaviour shared by the different types of quasiholes. As $u$ is decreased, however, its charge distribution becomes more extended, revealing the multifractal structure over increasingly large distances and approaching the distribution characterized in Fig.~\ref{fig:density}(e) in the $u\to0^+$ limit\footnote{Figure~\ref{fig:density} uses the projection of a localized Laughlin quasihole onto the ground-state subspace, whereas here we use a Gaussian trap. The two procedures yield consistent box exponents at the same system size (see SM).}. The hierarchy of scales is manifested in the Fibonacci steps of the charge distribution shown in Fig.~\ref{fig:pin}(b) - a direct consequence of our choice of $\alpha=3\varphi$.

A localized quasihole has three nearly degenerate bound states on the torus, one in each topological sector. We define $\Delta_{\rm trap}$ as the excitation gap above these three states (see SM). We also define the directional spread of the charge distribution as
\begin{equation}
 \xi_x^2=\frac{\int (x-\bar x)^2|\delta n(\mathbf r)|\,d^2r}
 {\int |\delta n(\mathbf r)|\,d^2r},
 \label{eq:directional-width}
\end{equation}
where $\bar x$ is its weighted mean and distances from the trap are evaluated using the nearest periodic image. The results for $\Delta_{\rm trap}$ and $\xi_x$ are shown in Figs.~\ref{fig:pin}(c,d) for the different types of quasihole. For the LLL quasihole, there is no dispersion to compete with the trap - an arbitrarily small $u$ localizes it and opens a gap $\Delta_{\rm trap}\propto u$. For the $\alpha=1$ quasihole, the energy varies quadratically with momentum near the band minimum, giving exponentially weak binding to a weak local trap ~\cite{Simon1976}. In particular, the gap is exponentially small, $\Delta_{\rm trap}\propto e^{-A/u}$, and the spread grows as $e^{A/(2u)}$, with a nonuniversal constant $A>0$. In the stripe regime, the quasihole is already localized in one direction, so the trap only needs to confine it along the extended direction. The quadratic dispersion along this direction gives $\Delta_{\rm trap}\propto u^2$ and $\xi_x\propto u^{-1}$.

The critical quasihole also exhibits power-law binding, but with exponents governed by its fractal spectrum. For the golden-mean frequency, the  dynamical exponent for the band-edge of the single quasihole spectrum is $z\simeq2.374$~\cite{PhysRevA.84.055601,Sinha2019,Liang2024} and gives $\Delta_{\rm trap}\propto u^{z/(z-1)}\simeq u^{1.73}$ (see SM). The critical scaling relation $\Delta_{\rm trap}/W_{\rm ref}\propto(\xi_x/\lambda)^{-z}$ then predicts $\xi_x/\lambda\propto u^{-1/(z-1)}\simeq u^{-0.73}$.
Both predictions agree with the weak-trap numerical results in Figs.~\ref{fig:pin}(c,d) (see SM). The exponents for the critical quasihole depend on the irrational frequency. For a typical irrational $\alpha$, using the band-edge scaling derived by Yeo and Crowley~\cite{Yeo2026,PhysRevB.98.134201} predicts a non-power-law trapping gap for the quasihole, $\Delta_{\rm trap}/W_{\rm ref}\simeq u^{\,1+1/[\zeta\ln\ln(1/u)]}$, with $\zeta\simeq1.418$ - still providing an asymptotically different scaling compared to the other types of quasihole.

Beyond their response to local trapping, these quasiholes can also be distinguished through their dynamics. In particular, an initially localized quasihole spreads ballistically along the stripe, while at criticality it exhibits anomalous dynamics in both directions (see End Matter).

\paragraph{Discussion.}
Our results reveal a Hofstadter butterfly for a fractionalized excitation, whose charge can be directionally localized or distributed over a multifractal hierarchy of distances. Varying the depth of a local trap provides a direct way to distinguish these quasiholes through their trapping gap and localization length. Graphene offers a particularly promising platform: moir\'e or patterned superlattices provide the periodic potential~\cite{Dean2013,Spanton2018,Forsythe2018}, while controlled single-anyon trapping and local tunnelling spectroscopy have been demonstrated in graphene quantum Hall devices~\cite{Valentini2026,Hu2025,Park2026}. Tunnelling probes of anyon dispersion~\cite{WangSenthil2026} could provide complementary access to the butterfly spectrum.

Our effective model is not restricted to the simple scalar potential used in the main text. More general periodic scalar and magnetic modulations generate additional onsite and hopping harmonics, allowing for richer quasihole phase diagrams including mobility edges and finite critical regions (see End Matter and SM). The types of quasiholes identified here should however persist in these more general cases, with the effective Harper couplings determining which phase is realized. Our description remains valid as long as the induced energy scales are small compared with the gap separating the quasihole manifold from other excitations.

An interesting complementary regime for future work is that of an FCI formed by fractionally filling a moir\'e-induced Chern band at zero magnetic field~\cite{Cai2023,Zeng2023,Park2023Transport,Xu2023Transport,Lu2024}, to which a weak or intermediate magnetic field is subsequently applied. In a generic FCI, anyons can already have a finite dispersion at zero applied magnetic field~\cite{ShiSenthil2025,PichlerSpectral2025,Nosov2026,Goncalves2026,LiuQuasiparticles2025,Yan2026,Iyer2026}. Applying a magnetic field introduces an additional flux through each lattice cell, raising the question of how these anyon bands and their localization properties evolve with this flux. An irrational magnetic flux through the modulation cell could then produce further families of anyon Hofstadter spectra and localization phenomena, shaped by the topology and quantum geometry of the anyon bands. A further interesting direction is the case of multiple anyons, where both exchange statistics and anyon-anyon interactions also become important ingredients. Combined with an irrational magnetic flux, these ingredients could stabilize new anyon quasiparticles~\cite{DufourOrso2012,XuClusters2025,GattuJain2025,Li2026,WangZaletelMolecules2026,Leask2026,Valentini2026}.

\paragraph{Acknowledgments.}
The authors thank Nicolas Regnault, Biao Lian, Shinsei Ryu, J. F. Mendez-Valderrama, Sam Garratt, Alex Jacoby and Philip Crowley for helpful discussions.  M.G. and T.P. are supported by a postdoctoral research fellowship
at the Princeton Center for Theoretical Science.  
The authors used OpenAI Codex (GPT-6 Astra) for code development and debugging, checks of analytical calculations and manuscript revision. The authors retain full responsibility for this work.

\bibliography{anyon_refs,harper_refs,main_refs,supplement_refs}

\clearpage
\raggedbottom
\section*{End Matter}
\input{end_matter}

\clearpage
\onecolumngrid
\clearpage
\begin{bibunit}[apsrev4-2]
\input{supplement}
\end{bibunit}
\end{document}

%% file: end_matter.tex
\paragraph{Periodic magnetic modulation.}
To obtain the contribution of a periodic magnetic modulation to Eq.~\eqref{eq:projected-hamiltonian}, we take a periodic field $B_z=-B+\delta B(\mathbf r)$, where $\delta B(\mathbf r)=\sum_{\mathbf G\ne0}\delta B_{\mathbf G}e^{i\mathbf G\cdot\mathbf r}$. In the Aharonov--Casher construction~\cite{AharonovCasher1979}, the electron band remains exactly flat while each orbital is multiplied by a periodic factor $e^{-w(\mathbf r)/2}$, with Fourier coefficients $w_{\mathbf G}=2e\,\delta B_{\mathbf G}/(\hbar|\mathbf G|^2)$. Multiplying each orbital by $e^{-w(\mathbf r)/2}$ preserves the order-$D$ zeros when two electrons coincide, leaving the quasiholes degenerate at zero energy for the local interaction with positive pseudopotentials $V_m$ at odd relative angular momenta $m<D$~\cite{TrugmanKivelson1985} (see SM). An additional weak long-range interaction $V$, such as Coulomb, can split this degeneracy by making the quasihole energy depend on its position~\cite{Schleith2026,Yan2026,Xiao2026}. In the uniform field, all quasihole states have the same interaction energy $E_V$ by magnetic translation symmetry, so $V_{K_y',K_y}=E_V\delta_{K_y',K_y}$.
To first order in $w$, each harmonic contributes $-w_{\mathbf G}[(V-E_V)\rho_{\mathbf G}]_{K_y',K_y}$, with the product taken before projection onto the quasihole manifold (see SM).
Since $V$ is translation invariant, $(V-E_V)\rho_{\mathbf G}$ projects onto the same magnetic translation as $\rho_{\mathbf G}$ in Eq.~\eqref{eq:density-form-factor}, with interaction form factor
\begin{equation}
 \chi(\mathbf G)=[U_{\mathbf d_{\mathbf G}}^\dagger(V-E_V)\rho_{\mathbf G}]_{K_y,K_y}.
 \label{eq:interaction-form-factor}
\end{equation}
Measured relative to $E_V$, $H_{\rm qh}$ retains the form of Eq.~\eqref{eq:projected-hamiltonian} with
\begin{equation}
 C_{\mathbf G}=v_{\mathbf G}f(\mathbf G)-w_{\mathbf G}\chi(\mathbf G).
 \label{em:eq:projected-hamiltonian}
\end{equation}
At higher orders, the magnetic modulation can generate additional Fourier harmonics (see SM).

\paragraph{Quasihole charge distribution.}
The charge distributions in Fig.~\ref{fig:density} are obtained by projecting a localized Laughlin quasihole onto the ground state manifold of $H_{\rm qh}$ [Eq.~\eqref{eq:filtered-preparation}]. Here we provide additional details on this projection for the different types of quasihole. 

For the unpinned Hamiltonian $H_{\rm qh}|\psi_a\rangle=E_a|\psi_a\rangle$, let $E_\star=\min_a E_a$. On each finite torus we define
\begin{equation}
 P_0=\sum_{a:E_a=E_\star}|\psi_a\rangle\langle\psi_a|,
 \label{em:eq:groundprojector}
\end{equation}
where the eigenstates are orthonormal. We include all states at the ground energy and no excited states. In the flat LLL, the entire quasihole manifold has zero energy, so $P_0=P$. For the Harper approximants $\alpha=p/q$ on the $q\times q$ geometry, $H_{\rm qh}$ decomposes into $q$ identical $p$-site rings (see Fig.~\ref{fig:butterfly}(e)). Each ring has one ground state for the approximants used here (i.e. the degeneracies along $k_x$ are not exactly sampled for these approximants). Thus $\operatorname{rank}P_0=q$.
For the commensurate case $\alpha=1$ and $D=3$, the four degenerate ground states on the $281\times281$ torus in Fig.~\ref{fig:density}(b) give $\operatorname{rank}P_0=4$. Along each axis the two sampled ground momenta differ by approximately $2\pi/(3\lambda)$, giving the $3\lambda$ pattern through interference. On the $1268\times1268$ torus, only one band minimum lies on the momentum grid, so the ground state is unique and its density has period $\lambda$. This sensitivity to the momentum grid is a finite-size effect. The energy splittings between states near different minima vanish as $L^{-2}$, and even a weak local trap can mix them on a sufficiently large torus (see SM). We nonetheless use the unique ground state on the $1268\times1268$ torus to compute $\tau(q)$ in Fig.~\ref{fig:density}(e), since both profiles give the same large-scale exponent $\tau(q)=2(q-1)$.

\begin{figure}[tbp]
\centering
\includegraphics[width=\columnwidth]{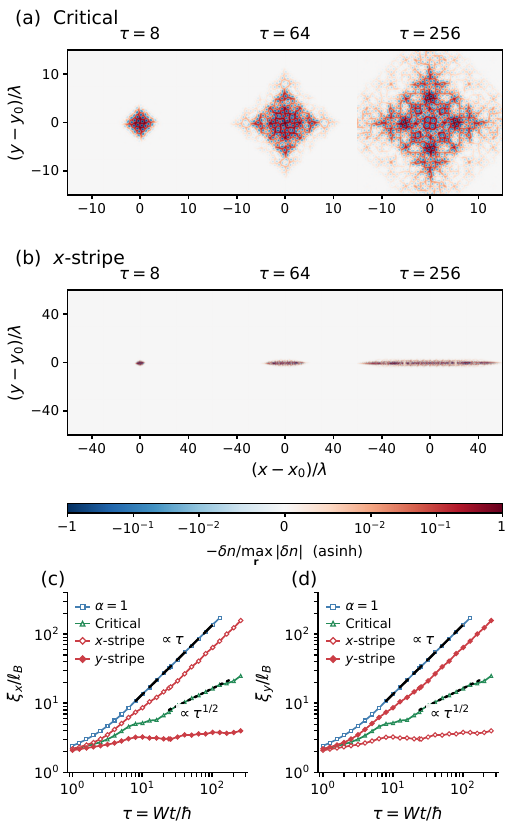}
\caption{\textbf{Quasihole dynamics.}
Evolution of an initially localized  LLL Laughlin quasihole under $H_{\rm qh}$.
(a,b) Charge distributions at $\tau=8,64,256$ for the critical and $x$-stripe quasiholes, respectively. Colors show $-\delta n/\max|\delta n|$ on a nonlinear scale to highlight smaller amplitues, normalized separately at each time. The critical quasihole spreads in both directions while retaining a fractal charge distribution. The stripe quasihole spreads only along $x$.
(c,d) Directional spreads $\xi_x$ and $\xi_y$ [Eq.~\eqref{eq:directional-width}] for the $\alpha=1$, critical, $x$-stripe and $y$-stripe quasiholes. Dashed and dotted lines show $t$ and $\sqrt{t}$ growth, respectively.
Here $\tau=tW_{\rm ref}/\hbar$. All results use tori containing $281\times281$ modulation cells, with $\alpha=1364/281$ for the critical and stripe cases. We verified convergence of the critical and stripe results by comparison with the smaller approximant $\alpha=665/137$ on $137\times137$ modulation cells (see SM).}
\label{fig:dynamics}
\end{figure}

\paragraph{Quasihole dynamics.}
We next examine the dynamics of the different types of quasiholes identified in the main text, summarized in Fig.~\ref{fig:dynamics}. We take the initial state $\rho_{\rm loc}$ [Eq.~\eqref{eq:filtered-preparation}] to be the equal mixture of the three Laughlin quasihole states localized at $\mathbf r_0=(\lambda/2,\lambda/2)$ in the uniform LLL. We evolve this state under $H_{\rm qh}$ as $\rho(t)=e^{-iH_{\rm qh}t/\hbar}\rho_{\rm loc}e^{iH_{\rm qh}t/\hbar}$. For each modulated case we use $\tau=tW/\hbar$, with $W=W_{\rm ref}$ the full bandwidth of $H_{\rm qh}$. In the unmodulated LLL, all states in the quasihole manifold have the same energy, so any initial state within this manifold has a stationary charge profile. At $\alpha=1$ the Bloch dispersion instead produces ballistic spreading in both directions, $\xi_x,\xi_y\propto t$ [Fig.~\ref{fig:dynamics}(c,d)].

The critical quasihole behaves quite differently: it also spreads in both directions but exhibits a fractal-like pattern [Fig.~\ref{fig:dynamics}(a)] with a width growing as $\sqrt{t}$ [Fig.~\ref{fig:dynamics}(c,d)]. To estimate this spreading at irrational flux $\alpha=3\varphi$, we consider a sequence of compatible rational approximants $p/q\to3\varphi$ with $p,q\to\infty$. Each approximant defines a periodic Harper problem with $p$ subbands, dispersing with both $k_x$ and $k_y$. The hopping distance is $d=3\lambda/\alpha$, so one Harper period spans a distance $pd$. A subband of energy width $\delta E$ disperses over a momentum interval $\delta k\sim1/(pd)$, giving a group velocity and a time to travel one period of order
\begin{align}
 v_{\rm g}&\sim\frac{\delta E}{\hbar\delta k}\sim\frac{pd\,\delta E}{\hbar},\nonumber\\
 t_p&\sim\frac{pd}{v_{\rm g}}\sim\frac{\hbar}{\delta E}.
 \label{em:eq:harper-crossing-time}
\end{align}
Thus the inverse subband width sets the propagation time across one period.
At the Harper critical point, the sum of the $p$ subband widths, excluding the gaps, scales as $|C_y|/p$~\cite{Last1994,JitomirskayaKonstantinovKrasovsky2022}. Their mean width therefore scales as $|C_y|/p^2$. Since the localized initial state overlaps with eigenstates over a broad range of quasihole energies, we take this mean as a representative energy width. This gives the estimate $t_p\sim\hbar p^2/|C_y|$. Since the distance reached on this time scale is of order $\xi(t_p)\sim pd$, eliminating $p$ gives $\xi(t)\sim d\sqrt{|C_y|t/\hbar}$. Since the two directions are equivalent at the critical point (due to $C_4$ symmetry), we have $\xi_x,\xi_y\propto\sqrt{t}$~\cite{Piechon1996,VidalMosseri2004,Purkayastha2018}.  This estimates the irrational limit by comparing propagation over one period of successively larger approximants: the period length grows as $p$, while its crossing time grows as $p^2$. At fixed rational flux, propagation over many identical periods is instead ballistic.

Finally, the stripe quasihole remains localized along one direction, while spreading ballistically along the other [Fig.~\ref{fig:dynamics}(b)].

%% file: supplement.tex
\makeatletter
\@ifclassloaded{revtex4-2}{\setcounter{page}{1}\setcounter{section}{0}\setcounter{equation}{0}\setcounter{figure}{0}
  \renewcommand{\theHsection}{SM.\arabic{section}}
  \renewcommand{\theHequation}{SM.\arabic{equation}}
  \renewcommand{\theHfigure}{SM.\arabic{figure}}
  \renewcommand{\p@subsection}{}
  \def\@extra@b@citeb{SM}\def\@extra@binfo{SM}
  \let\thebibliography\NAT@thebibliography
  \let\endthebibliography\endNAT@thebibliography
  \let\NAT@bibsetnum\NATx@bibsetnum
  \pdfbookmark[0]{Supplemental Material}{supplement-start}
  \let\SMaddtocontents\addtocontents
  \renewcommand{\addtocontents}[2]{\ifstrequal{#1}{toc}{\SMaddtocontents{smtoc}{#2}}{\SMaddtocontents{#1}{#2}}}
  \newcommand{\SMcontents}{\par\noindent\textbf{Contents}\par\@starttoc{smtoc}}
  \newcommand{\SMbibliography}[1]{\let\addtocontents\SMaddtocontents\putbib[#1]}
}{\let\SMcontents\tableofcontents
  \newcommand{\SMbibliography}[1]{\bibliographystyle{apsrev4-2}\bibliography{#1}}
}
\makeatother
\renewcommand{\thesection}{S\arabic{section}}
\renewcommand{\theequation}{S\arabic{equation}}
\renewcommand{\thefigure}{S\arabic{figure}}
\renewcommand{\thepage}{S\arabic{page}}
\renewcommand{\thesubsection}{\thesection.\arabic{subsection}}
\setcounter{tocdepth}{2}
\setcounter{secnumdepth}{2}
\setlength{\parindent}{1.3em}
\setlength{\parskip}{0.18em}
\allowdisplaybreaks[2]
\raggedbottom
\providecommand{\Tr}{\operatorname{Tr}}
\begin{center}
{\large Supplemental Material for}\\[4pt]
{\LARGE\bfseries Anyon Hofstadter butterfly}
\end{center}
\SMcontents
\clearpage

\section{Effective quasihole Hamiltonian}\label{sm:model}

In this section, we derive in detail the effective quasihole Hamiltonian considered in the main text.

\subsection{Laughlin quasihole manifold in a uniform field}\label{sm:manifold}

We consider $N_e$ electrons of charge $-e$ in the lowest Landau level of a uniform field $B_z=-B$, with $e,B>0$ and $\ell_B^2=\hbar/(eB)$. On a rectangular torus with one flux quantum added to the $\nu=1/D$ Laughlin state with positive odd $D$,
\begin{equation}
 N_\phi=DN_e+1,\qquad A=L_xL_y=2\pi\ell_B^2N_\phi,\qquad \operatorname{rank}P=N_\phi .
 \label{sm:eq:qhcount}
\end{equation}
Here $P$ projects onto the single-quasihole zero modes of the pseudopotential Hamiltonian $H_{\rm parent}$~\cite{Laughlin1983,HaldaneRezayi1985,BernevigRegnault2012}. For fermionic Laughlin states at $\nu=1/D$, with odd $D\ge3$, this Hamiltonian is
\begin{equation}
 H_{\rm parent}=\sum_{\substack{m=1,3,\ldots\\m<D}}V_m\sum_{i<j}\mathcal P_{ij}^{(m)},\qquad V_m>0 ,
\end{equation}
where $\mathcal P_{ij}^{(m)}$ is the LLL pair projector onto relative angular momentum $m$, periodized on the torus. The Laughlin state and its quasiholes vanish at least as $(z_i-z_j)^D$ when two electrons approach each other. They therefore have zero amplitude in every penalized pair channel and are exact zero modes for each odd $D$. At $D=3$ the sum contains only $V_1$, which we use for the numerical calculations. For $D=1$ the pseudopotential sum is empty. With $N_\phi=N_e+1$, the entire LLL many-electron Hilbert space is the one-hole manifold, of dimension $\binom{N_\phi}{N_e}=N_\phi$.  For $D\ge3$ the perturbations must be weak compared with the interaction gap, and for $D=1$ compared with the gap to higher Landau levels.

The LLL contains $N_\phi$ electron orbitals, so the filling is $N_e/N_\phi=N_e/(DN_e+1)$, implying an electron-number deficit of $N_e-N_\phi/D=-1/D$ with respect to the filling $1/D$, corresponding to a quasihole charge $e/D$. We add a weak scalar potential

\begin{equation}
 H_v=\sum_{i=1}^{N_e}v(\mathbf r_i),\qquad
 v(x+\lambda,y)=v(x,y+\lambda)=v(x,y).
 \label{sm:eq:scalarperturbation}
\end{equation}
Its first-order contribution within the quasihole manifold is $PH_vP$. We first construct the guiding-center basis in which this operator will be evaluated. An additional periodic magnetic modulation will be included in Sec.~\ref{sm:magnetic}.

\subsection{Many-body magnetic translations}\label{sm:translations}

We use Landau gauge $\mathbf A_0=-Bx\,\hat{\mathbf y}$. The many-body magnetic translation operator $U_{\mathbf a}$ displaces all $N_e$ electrons by $\mathbf a=(a_x,a_y)$. Its action on an $N_e$-electron wavefunction $\Psi$ is
\begin{equation}
 (U_{\mathbf a}\Psi)(\{\mathbf r_i\})=
 e^{ia_x\sum_i(y_i-a_y/2)/\ell_B^2}
 \Psi(\{\mathbf r_i-\mathbf a\}).
 \label{sm:eq:translationaction}
\end{equation}
Applying two such translations gives
\begin{equation}
 U_{\mathbf a}U_{\mathbf b}
 =e^{iN_e(\mathbf a\times\mathbf b)_z/(2\ell_B^2)}
 U_{\mathbf a+\mathbf b}
 =e^{iN_e(\mathbf a\times\mathbf b)_z/\ell_B^2}
 U_{\mathbf b}U_{\mathbf a}.
 \label{sm:eq:magneticproduct}
\end{equation}
The factor $N_e$ comes from translating all electrons.

On a torus, the wavefunction obeys magnetic periodic boundary conditions. In this gauge, moving any electron $i$ around either cycle gives
\begin{align}
 \Psi(\ldots,x_i+L_x,y_i,\ldots)
 &=e^{iL_xy_i/\ell_B^2}\Psi(\ldots,x_i,y_i,\ldots),\nonumber\\
 \Psi(\ldots,x_i,y_i+L_y,\ldots)
 &=\Psi(\ldots,x_i,y_i,\ldots),
 \label{sm:eq:magneticboundaryconditions}
\end{align}
with all other electron coordinates held fixed. For the translated wavefunction $\Psi_{\mathbf a}=U_{\mathbf a}\Psi$, Eq.~\eqref{sm:eq:translationaction} therefore gives
\begin{align}
 \Psi_{\mathbf a}(\ldots,x_i+L_x,y_i,\ldots)
 &=e^{iL_xy_i/\ell_B^2}e^{-ia_yL_x/\ell_B^2}
 \Psi_{\mathbf a}(\ldots,x_i,y_i,\ldots),\nonumber\\
 \Psi_{\mathbf a}(\ldots,x_i,y_i+L_y,\ldots)
 &=e^{ia_xL_y/\ell_B^2}\Psi_{\mathbf a}(\ldots,x_i,y_i,\ldots).
 \label{sm:eq:boundarycommutators}
\end{align}
To obey the same boundary conditions, the two extra phases must equal one. Using $L_xL_y=2\pi N_\phi\ell_B^2$, the allowed displacements are therefore
\begin{equation}
 \mathbf a=(s_xL_x,s_yL_y)/N_\phi,\qquad s_x,s_y\in\mathbb Z .
 \label{sm:eq:allowedtranslations}
\end{equation}
These many-body translations commute with the uniform interaction Hamiltonian and with $P$.

The electron number-density operator is $\hat n(\mathbf r)=\sum_i\delta^{(2)}(\mathbf r-\mathbf r_i)$. Equation~\eqref{sm:eq:translationaction} gives
\begin{equation}
 \langle U_{\mathbf a}\Psi|\hat n(\mathbf r)|U_{\mathbf a}\Psi\rangle
 =\langle\Psi|\hat n(\mathbf r-\mathbf a)|\Psi\rangle .
 \label{sm:eq:translateddensity}
\end{equation}
Thus translating all electrons also translates the quasihole charge profile by $\mathbf a$.

We define the primitive many-body translations as
\begin{equation}
 T_x=U_{(L_x/N_\phi,0)},\qquad
 T_y=U_{(0,L_y/N_\phi)},\qquad
 T_xT_y=e^{2\pi iN_e/N_\phi}T_yT_x .
 \label{sm:eq:primitivetranslations}
\end{equation}
This choice of periodic boundary conditions gives $T_x^{N_\phi}=T_y^{N_\phi}=1$.

\subsection{Quasihole orbitals at fixed transverse momentum}\label{sm:commensuration}

For a Harper approximant with electronic flux $\alpha=B\lambda^2/(h/e)=p/q$, where $p$ and $q$ are coprime positive integers, we use a square torus of side $L=q\lambda$. It contains $q^2$ modulation cells and
\begin{equation}
 N_\phi=\alpha q^2=pq=DN_e+1,\qquad
 a_0=L/N_\phi=\lambda/p .
 \label{sm:eq:squarecount}
\end{equation}
Here $a_0$ is the displacement generated by $T_x$ or $T_y$. The potential has period $\lambda$ along $y$, so $[H_v,T_y^p]=0$, with $T_y^p=U_{(0,\lambda)}$. We define the crystal momentum $k_y$  eigenstates as
\begin{equation}
 T_y^p|n,k_y\rangle=e^{-ik_y\lambda}|n,k_y\rangle,\qquad
 k_y\in\frac{2\pi}{L}\mathbb Z,\quad 0\le k_y<\frac{2\pi}{\lambda}.
 \label{sm:eq:blochphase}
\end{equation}
where the allowed values of $k_y$ directly follow from $(T_y^p)^q=T_y^{N_\phi}=1$.

We construct these orbitals by translating a normalized reference state $|{\rm ref}\rangle$ with $T_y|{\rm ref}\rangle=|{\rm ref}\rangle$, whose guiding center defines $X=0$. Equation~\eqref{sm:eq:primitivetranslations} gives
\begin{equation}
 T_y^pT_x^m|{\rm ref}\rangle
 =e^{-2\pi iN_em/q}T_x^m|{\rm ref}\rangle,\qquad m\in\mathbb Z .
 \label{sm:eq:fixedmomentumcommutator}
\end{equation}
To obtain momentum $k_y$, this phase must equal $e^{-ik_y\lambda}$, requiring $N_em\equiv Lk_y/(2\pi)\pmod q$. Since $DN_e=pq-1$, the solutions are $m=qn-DLk_y/(2\pi)$ with integer $n$. Their guiding centers are $X_n=ma_0$, giving the basis
\begin{align}
 |n,k_y\rangle&=U_{(X_n,0)}|{\rm ref}\rangle,\nonumber\\
 X_n&=n\delta X-D\ell_B^2k_y,\qquad
 \delta X=qa_0=\frac{\lambda}{\alpha}.
 \label{sm:eq:momentumcenters}
\end{align}
Thus $T_x^q|n,k_y\rangle=|n+1,k_y\rangle$, and each increment of $n$ translates the many-electron density profile by $\delta X$ along $x$ [Eq.~\eqref{sm:eq:translateddensity}]. On our torus $n=0,\ldots,p-1$. Their $T_y$ eigenvalues differ by a factor $e^{-2\pi iN_e/p}$ and are distinct because $\gcd(N_e,p)=1$, which proves that the $p$ states are orthogonal. The $p$ states in each of the $q$ momentum blocks therefore exhaust the $N_\phi=pq$ quasihole states. 

\subsection{Density harmonics and quasihole hopping}\label{sm:projection}

We now evaluate $PH_vP$ in the basis $|n,k_y\rangle$. Let $\mathbf G$ run over reciprocal vectors compatible with the torus. We expand the potential and define the charge density harmonics by
\begin{equation}
 v(\mathbf r)=\sum_{\mathbf G\ne0}v_{\mathbf G}e^{i\mathbf G\cdot\mathbf r},\qquad
 \rho_{\mathbf G}=\sum_{i=1}^{N_e}e^{i\mathbf G\cdot\mathbf r_i}.
\end{equation}
The many-electron perturbation and its projection are
\begin{equation}
 H_v=\sum_{\mathbf G\ne0}v_{\mathbf G}\rho_{\mathbf G},\qquad
 PH_vP=\sum_{\mathbf G\ne0}v_{\mathbf G}P\rho_{\mathbf G}P .
 \label{sm:eq:scalarfourierprojection}
\end{equation}
Thus the required matrix elements are those of $P\rho_{\mathbf G}P|n,k_y\rangle$. Reality of $v$ gives $v_{-\mathbf G}=v_{\mathbf G}^*$. We set $v_{\mathbf0}=0$ since it only gives a common energy shift. For the square-periodic potential, only $\mathbf G=h\mathbf G_x+k\mathbf G_y$ occur, with integer $h,k$, $\mathbf G_x=G\hat{\mathbf x}$, $\mathbf G_y=G\hat{\mathbf y}$ and $G=2\pi/\lambda$.

The density operator transforms under a simultaneous translation as
\begin{equation}
 U_{\mathbf a}\rho_{\mathbf G}U_{\mathbf a}^\dagger
 =e^{-i\mathbf G\cdot\mathbf a}\rho_{\mathbf G}.
 \label{sm:eq:densitycovariance}
\end{equation}
For the harmonics of the periodic modulation, $e^{-iG_y\lambda}=1$, so $\rho_{\mathbf G}$ commutes with $T_y^p=U_{(0,\lambda)}$ and preserves the chosen $k_y$ block.
 For any torus reciprocal vector $\mathbf G=2\pi(n_x/L_x,n_y/L_y)$, the displacement
\begin{equation}
 \mathbf d_{\mathbf G}=D\ell_B^2\hat{\mathbf z}\times\mathbf G
 =(-Dn_yL_x,Dn_xL_y)/N_\phi
 \label{sm:eq:displacement}
\end{equation}
is allowed by Eq.~\eqref{sm:eq:allowedtranslations}. A magnetic translation by this vector obeys
\begin{equation}
 U_{\mathbf a}U_{\mathbf d_{\mathbf G}}U_{\mathbf a}^\dagger
 =e^{iDN_e\mathbf G\cdot\mathbf a}U_{\mathbf d_{\mathbf G}}
 =e^{-i\mathbf G\cdot\mathbf a}U_{\mathbf d_{\mathbf G}} .
 \label{sm:eq:matchedcovariance}
\end{equation}
The first equality follows from Eq.~\eqref{sm:eq:magneticproduct} with $(\mathbf a\times\mathbf d_{\mathbf G})_z=D\ell_B^2\,\mathbf a\cdot\mathbf G$, and the last equality uses $DN_e=N_\phi-1$ and $N_\phi\mathbf G\cdot\mathbf a\in2\pi\mathbb Z$.
Thus $PU_{\mathbf d_{\mathbf G}}^\dagger\rho_{\mathbf G}P$ commutes with both $T_x$ and $T_y$.
Since $T_x$ cycles through all $N_\phi$ distinct $T_y$ eigenstates in the quasihole manifold, this operator is proportional to $P$. Therefore
\begin{equation}
 P\rho_{\mathbf G}P=f(\mathbf G)P U_{\mathbf d_{\mathbf G}}P,\qquad
 f(\mathbf G)=\langle\Psi|U_{\mathbf d_{\mathbf G}}^\dagger\rho_{\mathbf G}|\Psi\rangle ,
 \label{sm:eq:scalardensity}
\end{equation}
for any normalized quasihole state $|\Psi\rangle$. 

In the basis of the main text, $T_y|K_y\rangle=e^{-iK_yL_y/N_\phi}|K_y\rangle$.
For a nonzero matrix element of $\rho_{\mathbf G}$, Eq.~\eqref{sm:eq:densitycovariance} requires $K_y'=K_y+G_y$ modulo $2\pi N_\phi/L_y$.
As in Eq.~\eqref{sm:eq:momentumcenters}, we set $|K_y\rangle=T_x^m|{\rm ref}\rangle$ with $X=mL_x/N_\phi$.
Equation~\eqref{sm:eq:primitivetranslations} gives $N_em\equiv K_yL_y/(2\pi)\pmod{N_\phi}$, so $DN_e=N_\phi-1$ implies $X=-D\ell_B^2K_y\bmod L_x$.

For $\mathbf d_{\mathbf G}=(d_x,d_y)$, Eq.~\eqref{sm:eq:magneticproduct} gives $U_{\mathbf d_{\mathbf G}}=e^{-iN_ed_xd_y/(2\ell_B^2)}U_{(d_x,0)}U_{(0,d_y)}$.
The $x$ translation shifts $X$ by $d_x$ without an additional phase, while the $y$ translation contributes $e^{-iK_yd_y}=e^{iG_xX}$.
Using $d_y=D\ell_B^2G_x$ in Eq.~\eqref{sm:eq:scalardensity}, we obtain
\begin{equation}
\langle K_y'|\rho_{\mathbf G}|K_y\rangle
 =f(\mathbf G)\,e^{iG_x(X-DN_ed_x/2)}\delta_{K_y',K_y+G_y}.
 \label{sm:eq:momentumdensity}
\end{equation}

For both axial harmonics, $G_xd_x=0$. Defining $d=D\ell_B^2G=D\delta X$, we have
\begin{equation}
 \mathbf d_{\mathbf G_x}=(0,d),\qquad
 \mathbf d_{\mathbf G_y}=(-d,0).
 \label{sm:eq:axialdisplacements}
\end{equation}
Hence $U_{\mathbf d_{\mathbf G_x}}=T_y^{Dq}$ and $U_{\mathbf d_{\mathbf G_y}}=T_x^{-Dq}$. Writing $\kappa_y=k_y\lambda$ and $\theta_n=GX_n=2\pi n/\alpha-(d/\lambda)\kappa_y$, Eqs.~\eqref{sm:eq:primitivetranslations} and \eqref{sm:eq:momentumcenters} give
\begin{align}
 T_y^{Dq}|n,k_y\rangle
 &=e^{i\theta_n}|n,k_y\rangle,\nonumber\\
 T_x^{-Dq}|n,k_y\rangle&=|n-D,k_y\rangle .
 \label{sm:eq:axialtranslations}
\end{align}
The action of the projected density harmonics is consequently
\begin{align}
 P\rho_{\mathbf G_x}P|n,k_y\rangle
 &=f(\mathbf G_x)e^{i\theta_n}|n,k_y\rangle,\nonumber\\
 P\rho_{\mathbf G_y}P|n,k_y\rangle
 &=f(\mathbf G_y)|n-D,k_y\rangle .
 \label{sm:eq:axialdensityaction}
\end{align}
The $x$ harmonic is diagonal in the guiding-center basis, while the $y$ harmonic connects guiding centers $D$ orbitals apart, with distance $d=D\delta X$. The negative harmonics give the Hermitian-conjugate actions.

For $v(x,y)=V_x\cos(Gx)+V_y\cos(Gy)$, we define
\begin{equation}
 C_x=\tfrac12V_xf(\mathbf G_x),\qquad
 C_y=\tfrac12V_yf(\mathbf G_y).
 \label{sm:eq:axial}
\end{equation}
Taking these amplitudes real, inserting Eq.~\eqref{sm:eq:axialdensityaction} into Eq.~\eqref{sm:eq:scalarfourierprojection} and writing  $|\psi(k_y)\rangle=\sum_n\psi_n|n,k_y\rangle$ gives
\begin{equation}
 E\psi_n=C_y(\psi_{n-D}+\psi_{n+D})
 +2C_x\cos\theta_n\,\psi_n .
 \label{sm:eq:harperky}
\end{equation}

For irrational $\alpha$, we take compatible approximants $\alpha_j=p_j/q_j\to\alpha$ with $p_j,q_j\to\infty$. The Harper coefficients converge on every fixed set of guiding centers while the magnetic period $q_j\lambda$ diverges. The limiting equation acts on $n\in\mathbb Z$. For $C_x\ne0$, its onsite potential is quasiperiodic and there is no longitudinal Bloch momentum.

In this limit, we write $n=a+Dm$, with $a=0,\ldots,D-1$, in which case hopping leaves $a$ unchanged, giving $D$ decoupled Harper chains:
\begin{equation}
 X_{a,m}=-D\ell_B^2k_y+a\delta X+md,\qquad
 GX_{a,m}=-\beta\kappa_y+\frac{2\pi a}{\alpha}+2\pi\beta m,\qquad
 \beta=\frac{D}{\alpha}=\frac d\lambda .
 \label{sm:eq:unwrappedchains}
\end{equation}
The index $n$ counts adjacent guiding-center orbitals, whereas $m$ counts hoppings along one chain. For irrational $\beta$, translating a chain by one site shifts its onsite phase by $2\pi\beta$. These shifts are dense modulo $2\pi$, and norm continuity in this phase implies that all infinite chains have the same spectrum, independently of $\kappa_y$. The phase offsets in Eq.~\eqref{sm:eq:unwrappedchains} need not produce $D$-fold degenerate levels at finite size.

\subsection{Periodic magnetic modulation}\label{sm:magnetic}

A periodic magnetic field can also induce quasihole dispersion while the electron band remains flat~\cite{Schleith2026,Yan2026,Xiao2026}. We take the Aharonov--Casher one-electron Hamiltonian~\cite{AharonovCasher1979}
\begin{equation}
 h_{\rm AC}=\frac{(\Pi_x-i\Pi_y)(\Pi_x+i\Pi_y)}{2m_e}
 =\frac{\boldsymbol\Pi^2+e\hbar B_z(\mathbf r)}{2m_e},\qquad
 \boldsymbol\Pi=-i\hbar\nabla+e\mathbf A .
\end{equation}
We take $B_z=-B+\delta B(\mathbf r)$, with zero-mean periodic modulation
\begin{equation}
 \delta B(\mathbf r)=\sum_{\mathbf G\ne0}\delta B_{\mathbf G}e^{i\mathbf G\cdot\mathbf r},\qquad
 \delta B_{\mathbf G}=\frac1A\int_A d^2r\,\delta B(\mathbf r)e^{-i\mathbf G\cdot\mathbf r},\qquad
 \delta B_{\mathbf0}=0 .
\end{equation}
Since the field is real, $\delta B_{-\mathbf G}=\delta B_{\mathbf G}^*$.

To construct the LLL orbitals in this field, we first define a real, dimensionless periodic function $w(\mathbf r)$ as the  solution of
\begin{equation}
 \nabla^2w(\mathbf r)=-\frac{2e}{\hbar}\delta B(\mathbf r).
\end{equation}
Solving this equation in Fourier space gives
\begin{equation}
w_{\mathbf G}=\frac{2e\,\delta B_{\mathbf G}}{\hbar|\mathbf G|^2}, \qquad w(\mathbf r)=\sum_{\mathbf G\ne0}w_{\mathbf G}e^{i\mathbf G\cdot\mathbf r},
\end{equation}
We choose $\mathbf A=\mathbf A_0+\delta\mathbf A$, with
\begin{equation}
 \delta\mathbf A=-\frac{\hbar}{2e}\hat{\mathbf z}\times\nabla w,
\end{equation}
so that $(\nabla\times\delta\mathbf A)_z=\delta B$. A uniform-field LLL orbital $\phi$ satisfies $(\Pi_x^0+i\Pi_y^0)\phi=0$, where $\boldsymbol\Pi^0=-i\hbar\nabla+e\mathbf A_0$. Multiplying $\phi$ by $e^{-w/2}$ cancels the extra vector-potential term in $\boldsymbol\Pi=\boldsymbol\Pi^0+e\delta\mathbf A$, giving
\begin{equation}
 (\Pi_x+i\Pi_y)(e^{-w/2}\phi)
 =e^{-w/2}(\Pi_x^0+i\Pi_y^0)\phi=0.
\end{equation}
Thus $e^{-w/2}\phi$ is a zero-energy orbital of $h_{\rm AC}$ in the nonuniform field. Applying this factor to every electron maps a uniform-field LLL many-electron state $\Psi$ to $\Gamma\Psi$, before normalization, with
\begin{equation}
 \mathcal W=\sum_iw(\mathbf r_i)=\sum_{\mathbf G\ne0}w_{\mathbf G}\rho_{\mathbf G},\qquad
 \Gamma=e^{-\mathcal W/2}.
\end{equation}

To retain exact quasihole zero modes in the nonuniform magnetic field, we use local real-space interactions that reproduce the pseudopotentials after projection into the uniform LLL. At $D=3$, a pair interaction proportional to $\nabla^2\delta^{(2)}(\mathbf r_i-\mathbf r_j)$ has only the fermionic $V_1$ pseudopotential after projection into the uniform LLL~\cite{TrugmanKivelson1985}. The higher $V_m$ can likewise be represented by linear combinations of Laplacian derivatives of the contact interaction, up to order $m$. Multiplication by $\Gamma$ preserves the factor $(z_i-z_j)^D$. Each term with $m<D$ therefore still annihilates these quasihole states. 

An additional weak long-range interaction $V$ can split this degeneracy. In the uniform field, $V$ commutes with both $T_x$ and $T_y$, so $PVP=E_VP$. We again take $|n,k_y\rangle$ to be the uniform-field guiding-center states of Eq.~\eqref{sm:eq:momentumcenters}, spanning the unperturbed quasihole manifold onto which $P$ projects. In the nonuniform field, we write a state in the deformed quasihole manifold as $|\psi\rangle=\Gamma\sum_{n,k_y}c_{nk_y}|n,k_y\rangle$. Projecting $V$ into this manifold gives
\begin{equation}
 Kc=ESc,\qquad K=P\Gamma V\Gamma P,\qquad S=P\Gamma^2P,\qquad
 H_{\rm eff}=S^{-1/2}KS^{-1/2}.
 \label{sm:eq:exactdeformedprojection}
\end{equation}
Here $c$ is the vector of coefficients $c_{n,k_y}$, and $K$ and $S$ are $N_\phi\times N_\phi$ matrices in the uniform-field basis $|n,k_y\rangle$. The matrix $S$ contains the overlaps of the deformed states $\Gamma|n,k_y\rangle$. Its eigenvalues are positive, and $S^{-1/2}$ is obtained by taking their inverse square roots in its eigenbasis. The states $\Gamma S^{-1/2}|n,k_y\rangle$ are then orthonormal, and $H_{\rm eff}$ is the matrix of $V$ in this basis. A scalar potential is included by replacing $V$ in $K$ with $V+\sum_i v(\mathbf r_i)$. This projection treats the added interaction and scalar potential to first order relative to the gap out of the deformed zero-mode manifold, which is a good approximation provided that this manifold and the Aharonov--Casher band remain isolated~\cite{Xiao2026}.

To obtain the expression used in the End Matter, we also expand in the magnetic modulation. To first order in $w$,
\begin{align}
 S&=P-P\mathcal WP+O(w^2),\qquad
 K=E_VP-\tfrac12P\{\mathcal W,V\}P+O(w^2),\nonumber\\
 H_{\rm mag}^{(1)}&=-\tfrac12P\{\mathcal W,V-E_V\}P .
 \label{sm:eq:overlapresponse}
\end{align}
When $V$ depends only on the electron positions, it commutes with $\mathcal W=\sum_iw(\mathbf r_i)$. Substituting $\mathcal W=\sum_{\mathbf G\ne0}w_{\mathbf G}\rho_{\mathbf G}$ into Eq.~\eqref{sm:eq:overlapresponse} gives
\begin{equation}
 H_{\rm mag}^{(1)}=-\sum_{\mathbf G\ne0}w_{\mathbf G}P(V-E_V)\rho_{\mathbf G}P .
 \label{sm:eq:magneticharmonics}
\end{equation}
We therefore need the matrix elements of $(V-E_V)\rho_{\mathbf G}$. Translation invariance of $V$ means that this operator transforms in the same way as $\rho_{\mathbf G}$. The argument leading to Eq.~\eqref{sm:eq:scalardensity} then gives the same quasihole displacement, with amplitude $\chi(\mathbf G)$ defined by
\begin{equation}
 P(V-E_V)\rho_{\mathbf G}P=\chi(\mathbf G)P U_{\mathbf d_{\mathbf G}}P,\qquad
 \chi(\mathbf G)=\langle\Psi|U_{\mathbf d_{\mathbf G}}^\dagger(V-E_V)\rho_{\mathbf G}|\Psi\rangle .
\end{equation}
Here $|\Psi\rangle$ is any normalized uniform-field quasihole state. Combining the magnetic contribution with $PH_vP$ from Eq.~\eqref{sm:eq:scalarfourierprojection}, and subtracting the constant contribution $E_V$, gives
\begin{align}
 H_{\rm qh}&=P\sum_{\mathbf G\ne0}C_{\mathbf G}U_{\mathbf d_{\mathbf G}}P,\label{sm:eq:effH}\\
 C_{\mathbf G}&=v_{\mathbf G}f(\mathbf G)-w_{\mathbf G}\chi(\mathbf G) .
 \label{sm:eq:bothresponses}
\end{align}
The sum includes all nonzero reciprocal lattice vectors, with $C_{-\mathbf G}=C_{\mathbf G}^*$. For example, $B_z=-B[1+\kappa\cos(\mathbf G\cdot\mathbf r)]$ gives $w_{\pm\mathbf G}=-\kappa/(\ell_B^2|\mathbf G|^2)$. Equation~\eqref{sm:eq:bothresponses} keeps terms of order $v$ and $Vw$, and omits $vw$, $Vw^2$ and corrections from mixing with states outside the quasihole manifold.

To show an example of the harmonics generated beyond first order, we expand Eq.~\eqref{sm:eq:exactdeformedprojection} to second order in $w$. Again for an interaction depending only on the electron positions, this gives
\begin{align}
 H_{\rm eff}-E_VP&=-P(V-E_V)\mathcal WP+H^{(2)}+O(w^3),\nonumber\\
 H^{(2)}&=\tfrac12P(V-E_V)\mathcal W^2P
 -\tfrac12\big\{P\mathcal WP,\,P(V-E_V)\mathcal WP\big\}.
 \label{sm:eq:secondorderdeformation}
\end{align}
The anticommutator comes from orthonormalization by $S^{-1/2}$. Products $w_{\mathbf G}w_{\mathbf G'}$ generate total wavevector $\mathbf G+\mathbf G'$, with amplitudes determined by projected interaction matrix elements and this normalization term. For example, if
\begin{equation}
 w(\mathbf r)=a_x\cos(Gx)+a_y\cos(Gy),
\end{equation}
with dimensionless $a_x,a_y$, the second-order wavevectors are
\begin{equation}
 \mathbf 0,\quad \pm2\mathbf G_x,\quad \pm2\mathbf G_y,\quad
 \pm(\mathbf G_x+\mathbf G_y),\quad\pm(\mathbf G_x-\mathbf G_y).
\end{equation}
After subtracting the uniform energy shift, these give an onsite term proportional to $\cos(2\theta_n)$, hopping between $n$ and $n\pm2D$, and phase-dependent hopping between $n$ and $n\pm D$, respectively, in the guiding-center basis of Eq.~\eqref{sm:eq:axialdensityaction}. Their coefficients are of order $a_x^2$, $a_y^2$ and $a_xa_y$. Higher orders generate further harmonics. The effective problem therefore remains that of a single quasihole, with a more general Harper Hamiltonian which allows for the richer features described in the main text, like mobility edges in the quasihole spectrum. 
For the numerical results in the main text and End Matter, we use the simplest case with $\delta B=0$ and the fermionic $V_1$ pseudopotential, with no additional interaction $V$, where we can already access the different possible types of anyons. 

\subsection{Diagonal harmonics and the extended Harper model}\label{sm:chain}

In this section, we briefly comment on the impact of diagonal harmonics $\mathbf G_x \pm \mathbf G_y$, which still allow a mapping to an extended Harper model with an analytically known phase diagram. We will see that these harmonics generate quasiperiodic hoppings along the Harper chain. To derive these terms, we denote the two axial translations by $Y=U_{\mathbf d_{\mathbf G_x}}$ and $X=U_{\mathbf d_{\mathbf G_y}}$. Their actions are given in Eq.~\eqref{sm:eq:axialtranslations}, with $\theta_n=2\pi n/\alpha-\beta\kappa_y$. Consequently
\begin{equation}
 YX|n,k_y\rangle=e^{i\theta_{n-D}}|n-D,k_y\rangle
 =e^{-2\pi i\beta}XY|n,k_y\rangle,\qquad \beta=D/\alpha=d/\lambda .
 \label{sm:eq:weylphase}
\end{equation}
The same relation follows from Eq.~\eqref{sm:eq:magneticproduct}, using $\beta N_\phi=D(L_x/\lambda)(L_y/\lambda)\in\mathbb Z$ and $DN_e=N_\phi-1$.

For a harmonic $h\mathbf G_x+k\mathbf G_y$, the displacement is $\mathbf d_{hk}=(-kd,hd)$. Applying the magnetic translation product gives
\begin{align}
 U_{\mathbf d_{hk}}&=e^{-i\pi\beta DN_ehk}Y^hX^k,\nonumber\\
 U_{\mathbf d_{hk}}|n,k_y\rangle
 &=(-1)^{\beta N_\phi hk}e^{ih(\theta_n-\pi\beta k)}|n-Dk,k_y\rangle .
 \label{sm:eq:translationphase}
\end{align}
For the corresponding density harmonic, Eq.~\eqref{sm:eq:scalardensity} therefore gives
\begin{equation}
 P\rho_{h\mathbf G_x+k\mathbf G_y}P|n,k_y\rangle
 =f(h\mathbf G_x+k\mathbf G_y)\,
(-1)^{\beta N_\phi hk}e^{ih(\theta_n-\pi\beta k)}|n-Dk,k_y\rangle .
 \label{sm:eq:generalharmonicmatrixelement}
\end{equation}
The midpoint phase follows from $DN_e=N_\phi-1$ and $\theta_n-\pi\beta k=G(X_n-kd/2)$. We absorb the torus sign into
\begin{equation}
 \bar C_{hk}=(-1)^{\beta N_\phi hk}C_{h\mathbf G_x+k\mathbf G_y}.
 \label{sm:eq:chaincoefficients}
\end{equation}
For axial harmonics $hk=0$, so their coefficients are unchanged. Considering the two simplest diagonal harmonics ($h=1$ and $k=\pm 1$), we define $C_+=\bar C_{1,1}$ and $C_-=\bar C_{1,-1}$. The positive-$x$ bond from $n$ to $n+D$ receives $C_y^*$ from $X^\dagger$, $C_-$ from the $(h,k)=(1,-1)$ harmonic, and $C_+^*$ from $(-1,-1)$. Therefore
\begin{align}
 E\psi_n&=2\operatorname{Re}(C_xe^{i\theta_n})\psi_n+
 t_{n-D}\psi_{n-D}+t_n^*\psi_{n+D},\nonumber\\
 t_n&=C_y^*+C_-e^{i(\theta_n+\pi\beta)}
                 +C_+^*e^{-i(\theta_n+\pi\beta)} .
 \label{sm:eq:extendedharper}
\end{align}
For real $C_x,C_y$ and equal real $C_+=C_-=C_{\rm d}$, substituting $\theta_n=2\pi n/\alpha-dk_y$ gives
\begin{align}
 E\psi_n={}&2C_x\cos\!\left(\frac{2\pi n}{\alpha}-dk_y\right)\psi_n
 +t_{n-D}\psi_{n-D}+t_n\psi_{n+D},\nonumber\\
 t_n={}&C_y+2C_{\rm d}\cos\!\left(\frac{2\pi n}{\alpha}-dk_y+\pi\beta\right).
 \label{sm:eq:extendedharperky}
\end{align}
Restricting to one chain $n=a+Dm$ produces the nearest-neighbor extended Harper equation with frequency $\beta$.
For Diophantine irrational $\beta$ the chain states are localized when $|C_x|$ is strictly the largest of $|C_x|,|C_y|,2|C_{\rm d}|$, extended when $|C_y|$ is strictly largest, and critical when $2|C_{\rm d}|$ is strictly largest~\cite{Han1994,Avila2017}. At $C_{\rm d}=0$ self-duality gives the critical point $|C_x|=|C_y|$~\cite{Harper1955,AubryAndre1980,Jitomirskaya1999}. Interchanging the axial amplitudes exchanges the two physical directions~\cite{Barelli1999,Paul2024}.

\subsection{Bloch bands at rational flux}\label{sm:rationalcounting}

For $\alpha=p/q$, a magnetic cell of size $q\lambda\times\lambda$ encloses $p$ flux quanta. A torus containing $N$ modulation cells has $N/q$ magnetic cells and $N_\phi=\alpha N=pN/q$. Since $N/q$ is an integer, the single-quasihole condition $N_\phi=DN_e+1$ requires $\gcd(p,D)=1$.

The onsite potential in Eq.~\eqref{sm:eq:harperky} repeats after $p$ orbitals, over a distance $p\delta X=q\lambda$. Introducing $\kappa_x=k_xq\lambda$, the two dimensionless Bloch momenta $\kappa_x,\kappa_y\in[0,2\pi)$ give
\begin{align}
 E\psi_n&=2C_x\cos(2\pi qn/p-\beta\kappa_y)\psi_n+C_y(\psi_{n+D}+\psi_{n-D}),\label{sm:eq:generalrational}\\
 \psi_{n+p}&=e^{i\kappa_x}\psi_n .\label{sm:eq:rationalbloch}
\end{align}
For $N_x$ magnetic cells along $x$, the normalized Bloch orbitals and energy eigenstates are
\begin{align}
 |n,\mathbf k\rangle&=\frac1{\sqrt{N_x}}\sum_{\ell=0}^{N_x-1}
 e^{i\ell\kappa_x}|n+\ell p,k_y\rangle,\label{sm:eq:blochbasis}\\
 |\psi_{\mu,\mathbf k}\rangle&=\sum_{n=0}^{p-1}u_{\mu n}(\mathbf k)|n,\mathbf k\rangle .\label{sm:eq:blochstates}
\end{align}
Here $n,\mu=0,\ldots,p-1$ label the orbitals and bands, respectively. Periodic boundary conditions give $\kappa_x=2\pi m_x/N_x$ with integer $m_x$.

Since $\gcd(p,D)=1$, hopping by $D$ orbitals visits all $p$ orbitals before returning. Relabeling the amplitudes as $u_m=\psi_{Dm}$ gives
\begin{align}
 E u_m&=2C_x\cos(2\pi\beta m-\beta\kappa_y)u_m+C_y(u_{m-1}+u_{m+1}),\nonumber\\
 u_{m+p}&=e^{iD\kappa_x}u_m .\label{sm:eq:rationalblocks}
\end{align}
The boundary phase comes from $p$ hoppings advancing the guiding center by $Dp\delta X=Dq\lambda$, across $D$ magnetic cells. Therefore
\begin{equation}
 \operatorname{spec}H(\kappa_x+2\pi/D,\kappa_y)
 =\operatorname{spec}H(\kappa_x,\kappa_y).\label{sm:eq:momentumrepetition}
\end{equation}
The $p$ Bloch bands repeat $D$ times over $\kappa_x\in[0,2\pi)$.

\subsection{Hofstadter spectrum in Fig.~1(c)}\label{sm:butterflyconstruction}

For the plot in Fig.~1(c), we set $D=3$ and $C_x=C_y>0$, measuring energies in units of $C_y$. We obtain the bands from rational Harper matrices of the form in Eq.~\eqref{sm:eq:rationalblocks}, varying both Bloch momenta to find their edges~\cite{Hofstadter1976,JitomirskayaKonstantinovKrasovsky2022}. Figure~1(c) fills each band between its minimum and maximum. At each horizontal pixel in $0.55\le\alpha\le5.35$, we approximate $(D/\alpha)\bmod1$ by a fraction with denominator at most $144$.
Exact electronic fluxes $\alpha=p/q$ with $\gcd(p,3)\neq 1$ are excluded from the finite single-quasihole tori due to the quasihole requirement discussed in the previous section. In the plotted range these include $3/2,3/4,3/5,6/5,3$ and $9/2$. The butterfly however can include spectral weight for fluxes arbitrarily close to these values.

\section{Real-space charge density}\label{sm:density}\label{sm:numericalmodel}

We now provide details on the calculation of the quasihole charge densities shown in the main text. 

We use a square torus with $M$ modulation cells in each direction, so the total number of cells is $N=M^2$, the side length is $L=M\lambda$, and $N_\phi=\alpha N$.
For this torus, we will make a convenient relabeling of the uniform-field Laughlin quasihole basis. At fixed $k_y$, the guiding centers are separated by $\delta X=\lambda/\alpha$, but their positions $X_n=n\delta X-D\ell_B^2k_y$ also shift with $k_y$ [Eq.~\eqref{sm:eq:momentumcenters}]. For the Harper approximants, $M=q$, and the $q$ shifted grids contain $p$ states each. Combining them gives all $N_\phi=pq$ quasihole guiding-center states, with spacing $L/N_\phi$. We label these states by their positions,
\begin{equation}
 X_j=\frac{jL}{N_\phi},\qquad j=0,\ldots,N_\phi-1 .
 \label{sm:eq:combinedcenters}
\end{equation}
Thus ${|j\rangle}$ spans the same many-electron quasihole states as ${|n,k_y\rangle}$ for our finite torus, with the two labels combined into one. For these approximants, $n\to n+1$ within a fixed-$k_y$ sector corresponds to $j\to j+q$. 

To calculate the density, we express a normalized quasihole state in this basis as
\begin{equation}
 |\psi_a\rangle=\sum_{j=0}^{N_\phi-1}c_{ja}|j\rangle,\qquad
 \sum_j|c_{ja}|^2=1 .
 \label{sm:eq:densitycoefficients}
\end{equation}
For an eigenstate $H_{\rm qh}|\psi_a\rangle=E_a|\psi_a\rangle$, Eq.~\eqref{sm:eq:axialdensityaction} gives, at $D=3$ and periodic boundary conditions,
\begin{equation}
 E_a c_{ja}=2C_x\cos(GX_j)c_{ja}
 +C_y(c_{j+3M,a}+c_{j-3M,a}),\qquad j\bmod N_\phi .\label{sm:eq:dyn-action}
\end{equation}
For a Harper approximant, $M=q$ and $N_\phi=pq$. Reordering the orbitals as $j=pr+3qt\bmod pq$, with $r=0,\ldots,q-1$ and $t=0,\ldots,p-1$, gives $q$ identical $p\times p$ Harper blocks, each with onsite energy $2C_x\cos(2\pi3qt/p)$ and hopping $C_y$ between adjacent $t$ indices, taken modulo $p$.

At $\alpha=1$, $N_\phi=N=M^2$. Writing $j=r+Mm$ and Fourier transforming in $m$ gives
\begin{equation}
 E_{rk}=2C_x\cos(2\pi r/M)+2C_y\cos(6\pi k/M),
 \qquad r,k=0,\ldots,M-1 .\label{sm:eq:integerband}
\end{equation}
For comparison with the dispersive quasiholes in Figs.~2 and 3, we also consider the unmodulated LLL, where $C_x=C_y=0$ and the quasihole manifold remains degenerate.

\subsection{Charge density and microscopic form factor}

Once the coefficients $c_{ja}$ are known, we obtain the charge density using the projected density harmonics. We allow for a mixture of normalized quasihole states,
\begin{equation}
 \rho=\sum_aw_a|\psi_a\rangle\langle\psi_a|,\qquad
 w_a\ge0,\qquad \sum_aw_a=1 .
\end{equation}
Using $P\rho_{\mathbf k}P=f(\mathbf k)P U_{\mathbf d_{\mathbf k}}P$ from Eq.~\eqref{sm:eq:scalardensity}, the charge density relative to the uniform Laughlin liquid is
\begin{align}
 \delta n(\mathbf r)&=n(\mathbf r)-\frac{1}{2\pi D\ell_B^2}
 =\frac1A\sum_{\mathbf k}\delta n_{\mathbf k}e^{-i\mathbf k\cdot\mathbf r},\nonumber\\
 \delta n_{\mathbf k}&=\begin{cases}
 \displaystyle f(\mathbf k)\sum_a w_a\sum_{j,j'}
 c_{ja}^*\langle j|U_{\mathbf d_{\mathbf k}}|j'\rangle c_{j'a},&\mathbf k\ne0,\\[4pt]
 N_e-N_\phi/D=-1/D,&\mathbf k=0 .
 \end{cases}
 \label{sm:eq:physicaldensity}
\end{align}
The expectation values of the translations depend on the chosen quasihole state, while $f(\mathbf k)$ describes the microscopic electron-density profile of a quasihole~\cite{Liu2015}. 

\begin{figure}[tbp]
 \centering
 \includegraphics[width=\textwidth]{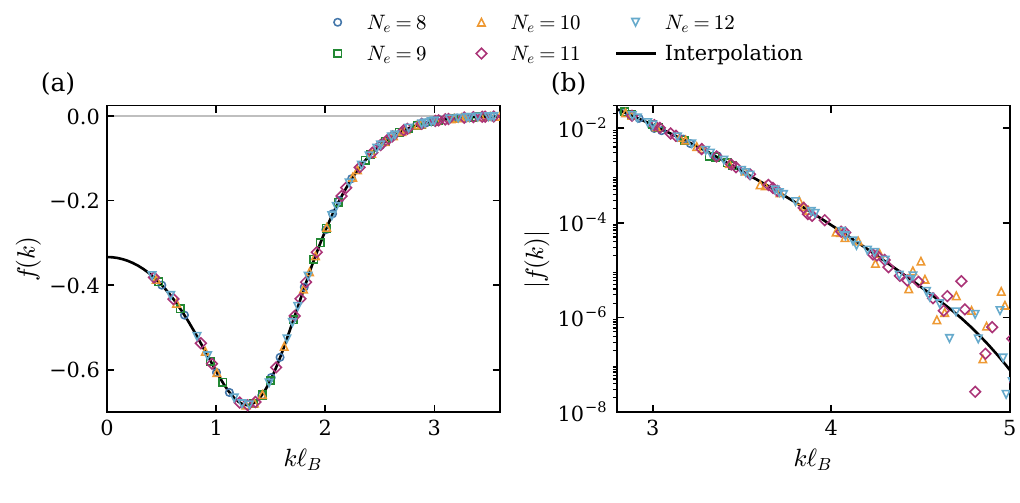}
 \caption{\textbf{Quasihole form factor and finite-size convergence.} Symbols show radial averages of $f(\mathbf k)$ for the $\nu=1/3$ Laughlin quasihole with the $V_1$ pseudopotential on square tori, with $N_\phi=3N_e+1$. The solid line is the $N_e=12$ interpolation used in the charge and dynamics calculations. (a) The form factor changes little with size where its magnitude is appreciable. (b) At large $k$, the form factor has small magnitude and is more sensitive to finite size. We regularize this tail as described in the text.}
 \label{sm:fig:formfactor}
\end{figure}

The remaining input is the microscopic form factor $f(\mathbf k)$, which we calculate by exact diagonalization of the uniform-field $V_1$ Hamiltonian on square tori with $N_\phi=3N_e+1$. In the electronic Landau-gauge basis, let $c_j^\dagger$ create an electron in orbital $j\bmod N_\phi$. For $\mathbf k=2\pi(n_x/L_x,n_y/L_y)$, the density operator projected into the electronic LLL is
\begin{equation}
 \rho^{\rm LLL}_{\mathbf k}=e^{-|\mathbf k|^2\ell_B^2/4}
 \sum_{j=0}^{N_\phi-1}e^{2\pi i n_x(j+n_y/2)/N_\phi}c^\dagger_{j+n_y}c_j .
 \label{sm:eq:electrondensity}
\end{equation}
The periodized $V_1$ Hamiltonian is proportional, up to an additive constant, to
\begin{equation}
 \sum_{\mathbf k}(1-|\mathbf k|^2\ell_B^2)
 \left[\rho^{\rm LLL}_{\mathbf k}\rho^{\rm LLL}_{-\mathbf k}
       -N_e e^{-|\mathbf k|^2\ell_B^2/2}\mathbf1\right].
 \label{sm:eq:microscopicparent}
\end{equation}
We obtain a normalized quasihole zero mode $|\Psi\rangle$ in one many-body momentum sector and evaluate the matrix element in Eq.~\eqref{sm:eq:scalardensity} to extract $f(\mathbf k)$, including the electronic LLL Gaussian.

In Fig.~\ref{sm:fig:formfactor} we compare the results for $N_e=8,\ldots,12$, showing convergence at low and intermediate momenta. We average the finite-torus values at equal $k=|\mathbf k|$ and use the $N_e=12$ data to construct a radial interpolation $\widetilde f(k\ell_B)$. We use a quintic spline in $(k\ell_B)^2$, with the charge constraint $\widetilde f(0^+)=-1/3$. To avoid interpolation oscillations at large $k$, we smoothly join the spline to a negative exponential whose logarithm is quartic in $k\ell_B$, fitted over $3\le k\ell_B\le4.5$. The spline is unchanged for $k\ell_B\le3$, and the tail is smoothly cut off over $4.5\le k\ell_B\le5.5$. 

Once the microscopic form factor has converged, this interpolation supplies its values on the much finer momentum grids of large quasihole tori without repeating the many-electron diagonalization. We use the same interpolation for all the charge and dynamics calculations.

With this interpolation, Eq.~\eqref{sm:eq:physicaldensity} can be evaluated directly from the amplitudes $c_{ja}$ and weights $w_a$. For $\mathbf k=(2\pi/L)(n_x,n_y)$, the translation shifts $j$ by $-Dn_y$, giving
\begin{equation}
 \delta n_{\mathbf k}=\widetilde f(|\mathbf k|\ell_B)
 \sum_a w_a\sum_j c^*_{j-Dn_y,a}c_{ja}
 e^{2\pi i n_x(j-Dn_y/2)/N_\phi},\qquad \mathbf k\ne0 .
 \label{sm:readout}
\end{equation}
All orbital indices are modulo $N_\phi$. An inverse Fourier transform gives $\delta n(\mathbf r)$.

\subsection{Localized Laughlin quasihole and ground-state projection}

To obtain the charge distributions in Fig.~2, we project a localized Laughlin quasihole onto the ground states of $H_{\rm qh}$. We first define the localized state microscopically. In the plane, a quasihole at $\eta=x_0+iy_0$ is obtained by inserting one zero at $\eta$ in each electron coordinate~\cite{Laughlin1983,Arovas1984},
\begin{equation}
 \Psi_\eta(\{z_i\})\propto\prod_{i=1}^{N_e}(z_i-\eta)\Psi_{\rm L}(\{z_i\}),\qquad z_i=x_i+iy_i,
 \label{sm:eq:localizedmicroscopic}
\end{equation}
where $\Psi_{\rm L}$ is the uniform-field Laughlin wavefunction. On the torus, the corresponding periodic wavefunctions have three topological sectors at $D=3$~\cite{Greiter2016}, labeled $a=0,1,2$. We expand these many-electron states in the guiding-center basis and take their equal mixture,
\begin{equation}
 |\psi_a^{\rm loc}\rangle=\sum_j c^{\rm loc}_{ja}|j\rangle,\qquad
 \rho_{\rm loc}=\frac13\sum_{a=0}^2|\psi_a^{\rm loc}\rangle\langle\psi_a^{\rm loc}| .
\end{equation}

We take $\mathbf r_0=(x_0,y_0)=(\lambda/2,\lambda/2)$. For each $j$, we choose the periodic image $\tilde j$ whose position $X=\tilde jL/N_\phi$ is nearest to $x_0$. Locally, the three sectors occupy interleaved sets of guiding centers: state $a$ has support at $\tilde j=\ldots,a-3,a,a+3,\ldots$.

For our large tori, we evaluate $c^{\rm loc}_{ja}$ using the bulk coherent-state representation of the localized Laughlin quasihole~\cite{SeidelLee2007}. The quasihole guiding-center coordinates obey $[\hat X,\hat Y]=i\ell_*^2$, with $\ell_*^2=D\ell_B^2$. In the $X$ representation, $\hat X=X$ and $\hat Y=-i\ell_*^2\partial_X$. Writing the amplitude at guiding-center coordinate $X$ as $c^{\rm loc}(X)$, the coherent-state condition $[\hat X-x_0+i(\hat Y-y_0)]|\psi_\eta^{\rm loc}\rangle=0$ gives
\begin{equation}
 \left[X-x_0+\ell_*^2\partial_X-iy_0\right]c^{\rm loc}(X)=0,
 \label{sm:eq:localcoherentcondition}
\end{equation}

With $\mathcal N_a$ chosen so that $\sum_j|c^{\rm loc}_{ja}|^2=1$, the solution of Eq.~\eqref{sm:eq:localcoherentcondition} on these guiding centers is
\begin{equation}
 c^{\rm loc}_{ja}=\begin{cases}
 \displaystyle\mathcal N_a\exp\!\left[-\frac{(X-x_0)^2}{2\ell_*^2}
          +i\frac{(X-x_0)y_0}{\ell_*^2}\right],
       &\tilde j=a+3m,\quad m\in\mathbb Z,\\[3pt]
 0,&\text{otherwise},
 \end{cases}
 \label{sm:eq:localcolumns}
\end{equation}
The basis states $|j\rangle$ obey the torus boundary conditions, and contributions from the omitted Gaussian images are exponentially small for $L\gg\ell_*$. The physical electron-density profile follows from Eq.~\eqref{sm:eq:physicaldensity} with the quasihole form factor $f(\mathbf k)$.

To perform the projection, let $H_{\rm qh}|\nu\rangle=E_\nu|\nu\rangle$ and $E_\star=\min_\nu E_\nu$. The projector $P_0$ and the normalized projected state are
\begin{equation}
 P_0=\sum_{E_\nu=E_\star}|\nu\rangle\langle\nu|,\qquad
 p_0=\Tr(P_0\rho_{\rm loc}),\qquad
 \rho_{\rm filt}=\frac{P_0\rho_{\rm loc}P_0}{p_0}\quad(p_0>0).
 \label{sm:filter}
\end{equation}
The amplitudes and weights entering Eq.~\eqref{sm:readout} are then
\begin{equation}
 c_{ja}=\frac{\langle j|P_0|\psi_a^{\rm loc}\rangle}
 {\sqrt{\langle\psi_a^{\rm loc}|P_0|\psi_a^{\rm loc}\rangle}},\qquad
 w_a=\frac{\langle\psi_a^{\rm loc}|P_0|\psi_a^{\rm loc}\rangle}{3p_0} .
\end{equation}

For the Harper approximants used here, each block in Eq.~\eqref{sm:eq:dyn-action} has one ground state, with normalized vector $|g_r\rangle$. Hence
\begin{equation}
 P_0=\sum_{r=0}^{q-1}|g_r\rangle\langle g_r|,\qquad
 \operatorname{rank}P_0=q .
 \label{sm:eq:harperprojector}
\end{equation}

The charge distributions in Fig.~2(a--d) use $M=281$ for all four cases, with $(p,q)=(1364,281)$ for the Harper quasiholes. At $\alpha=1$, the quasihole band has minima separated by $2\pi/(3\lambda)$ along each axis. On the $M=281$ torus, four ground states sample these minima equally closely, with $k_x\lambda,k_y\lambda\in\{\pm 2\pi(47/281)\}$. For two of these states with different $k_x$, the relative phase advances by $2\pi(94/281)$ per cell along $x$, and likewise along $y$ for states with different $k_y$. After three cells the phase advance is $2\pi+2\pi/281$, accounting for the small deviation from exact period tripling in Fig.~2(b). For comparison, $P_0$ also includes four ground states at $M=137$, while at $M=1268$ it selects a single Bloch state whose density has period $\lambda$.

\subsection{Multifractal exponents of the charge distribution}

We extract $\tau(q)$ from the box sums of $|\delta n|$. On the square torus of side $L$ and area $A=L^2$, we label each modulation cell of side $\lambda$ by $c$. We define $m_c$ as the fraction of the total integrated $|\delta n|$ contained in cell $c$,
\begin{equation}
 m_c=\frac{\int_c|\delta n(\mathbf r)|\,d^2r}{\int_A|\delta n(\mathbf r)|\,d^2r},\qquad
 m_c\ge0,\quad \sum_c m_c=1.
 \label{sm:eq:cellmass}
\end{equation}
For a square box $B$ of side $b$, with $b/\lambda$ an integer, we sum the weights of the cells inside it,
\begin{equation}
 \mu_B(b)=\sum_{c\in B}m_c.
\end{equation}
We place a box at every modulation-cell corner and include cells across the torus boundaries periodically. Summing over all these box positions gives the translation-averaged partition sum
\begin{equation}
 Z_q(b)=\left(\frac{\lambda}{b}\right)^2
 \sum_{B:\mu_B(b)>0}\mu_B(b)^q,\qquad
 \log Z_q(b)=\tau(q)\log(b/L)+\text{constant}.
\end{equation}
The prefactor makes $Z_1=1$. A fully delocalized profile satisfies $\tau(q)=2(q-1)$~\cite{EversMirlin2008}. For the stripe quasihole, the profile is only delocalized in one direction, so $\tau(q)=q-1$ in the thermodynamic limit, although smaller $q$ suffers stronger finite-size corrections since it probes the weaker density tails.

For the LLL, $\alpha=1$ and stripe quasiholes, we vary $b$ at fixed $L$. We perform linear fits at integer $b/\lambda\ge3$ with $0.04\le b/L\le0.25$. We take the error bars as the largest between the slope standard error and the change in slope when the lower fit cutoff is raised to $0.08$ or $0.12$.

\begin{figure}[H]
 \centering
 \includegraphics[width=\textwidth]{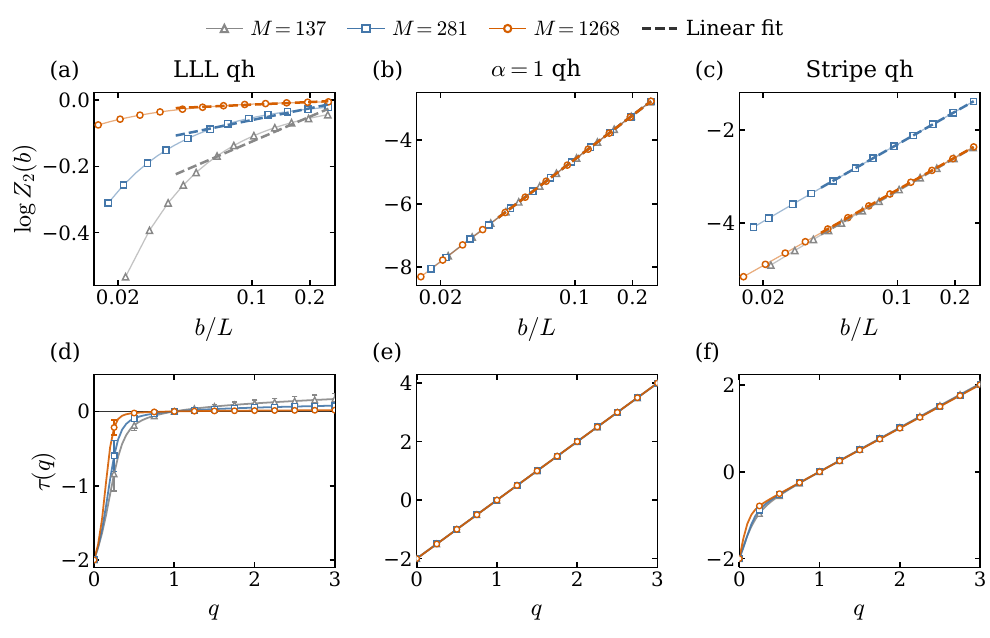}
 \caption{\textbf{Box-scaling fits and size dependence of the multifractal exponents.}  Columns show the LLL, $\alpha=1$ and stripe quasiholes. (a--c) Symbols show the calculated $\log Z_2(b)$, and dashed lines are the linear fits over $0.04\le b/L\le0.25$. (d--f) Resulting $\tau(q)$ for $M=137,281,1268$.  The stripe quasihole uses $(p,q)=(665,137),(1364,281),(6155,1268)$.}
 \label{sm:fig:boxfits}
\end{figure}

Figure~\ref{sm:fig:boxfits} shows example fits at $q=2$ and the resulting $\tau(q)$ for $M=137,281,1268$. At $\alpha=1$, the box fits give $\tau(2)=1.9994$ at $M=281$ and $2.0000$ at $M=1268$, although the projected densities have different periods. The localized LLL quasihole has larger finite-size corrections, particularly at small $q$, as expected. For the critical quasihole, the slope of $\log Z_2(b)$ depends appreciably on the range of box sizes even at $M=1268$. We therefore fix $b=\lambda$ and extract $\tau(q)$ by varying $L$, averaging the log moments at each size over the boundary twists defined in Eq.~\eqref{sm:eq:guidingtwists}.

\subsection{Comparison with a single hole}\label{sm:hole}

To compare the quasihole charge distribution with that of an ordinary hole, we repeat the calculation for one missing electron in a filled LLL. This corresponds to $D=1$, with $\ell_*=\ell_B$ and
\begin{equation}
 f_1(\mathbf k)=-e^{-|\mathbf k|^2\ell_B^2/4},\qquad
 \delta n_{\rm h}(\mathbf r)=-|\psi_{\rm h}(\mathbf r)|^2,
\end{equation}
where $\psi_{\rm h}$ is the normalized orbital of the missing electron. The hole carries charge $e$ and has a nonnegative charge profile, without the screening depletions of the charge-$e/3$ quasihole. Its localized reference is a single coherent state, and we project it onto the ground states of the corresponding $D=1$ Hamiltonian using Eq.~\eqref{sm:filter}.

\begin{figure}[H]
 \centering
 \includegraphics[width=\textwidth]{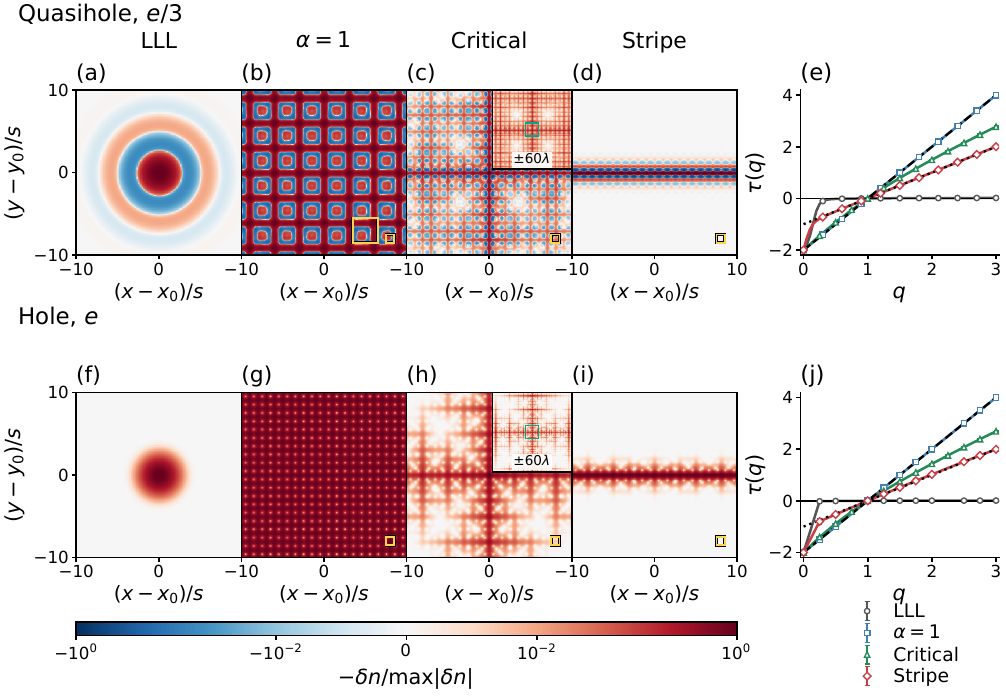}
 \caption{\textbf{Charge distributions of a quasihole and a single hole in the LLL.} The top row shows the quasihole and the bottom row the hole, using the ground-state projection of Eq.~\eqref{sm:filter}. The coordinate unit is $s=\ell_B$ for the unmodulated LLL and $s=\lambda$ otherwise. The quasihole maps use the same $M=281$ data as Fig.~2(a--d), with $(p,q)=(1364,281)$ for the Harper cases. The hole maps use $M=1268$ for the LLL and $\alpha=1$ cases and $(p,q)=(1364,843)$ with $M=843$ for the Harper cases, giving the same $\beta=843/1364$ as the quasihole. The critical insets show $\pm60\lambda$. The small yellow squares mark one modulation cell and the larger square in (b) has side $3\lambda$. In (e,j) the critical exponents $\tau(q)$ come from Fig.~\ref{sm:fig:critical-scaling}(c). The other curves use box fits at $M=1268$, except for the stripe hole ($M=3804$). Dotted and dashed lines denote $q-1$ and $2(q-1)$, respectively.}
 \label{sm:fig:hole-density}
\end{figure}

For the commensurate case we take $\alpha=1$ for both particles. The single-hole band has one minimum in the Brillouin zone. On the even $M=1268$ torus this minimum is sampled exactly and its Bloch density has period $\lambda$ [Fig.~\ref{sm:fig:hole-density}(g)]. On an odd torus, degenerate momenta on either side of the same minimum differ by $2\pi/L$, giving interference on the scale of $L$ if coherently superposed. The $3\lambda$ pattern seen for the quasihole in Fig.~\ref{sm:fig:hole-density}(b) is therefore absent for the hole. For the stripe and critical cases we take $\alpha_{\rm h}=\alpha_{\rm qh}/3$, so that the two Harper Hamiltonians have the same frequency $\beta=D/\alpha$ for each pair of finite tori. Even at matching frequencies the charge profiles differ. The quasihole shows alternating regions of electron deficit and excess, while the hole shows only an electron deficit [Fig.~\ref{sm:fig:hole-density}(c,d,h,i)]. 

\begin{figure}[H]
 \centering
 \includegraphics[width=\textwidth]{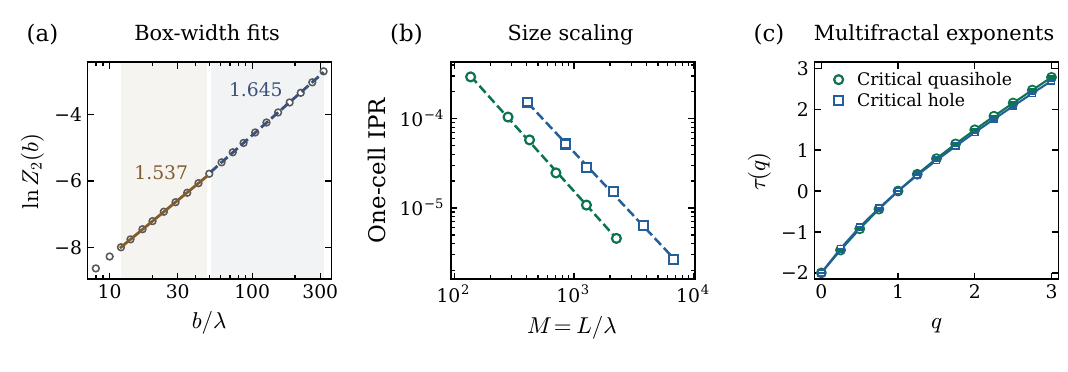}
 \caption{\textbf{Multifractal scaling at the Harper critical point.} (a) Box sums for the quasihole at $M=1268$ with periodic boundary conditions. The two fits give $\tau(2)=1.537$ over $12\le b/\lambda\le48$ and $1.645$ over $51\le b/\lambda\le317$. (b) Inverse participation ratio $Z_2(\lambda)=\sum_c m_c^2$ for the quasihole and hole at matched Harper frequency $\beta=1/\varphi$ ($\alpha_{\rm h}=\alpha_{\rm qh}/3$). Symbols show the geometric mean over boundary twists and dashed lines are fits. The horizontal axis is the side of each torus in modulation periods, with $M_{\rm h}=3M_{\rm qh}$. The six matched systems have $(p,M_{\rm qh},M_{\rm h})=(665,137,411)$, $(1364,281,843)$, $(2063,425,1275)$, $(3427,706,2118)$, $(6155,1268,3804)$ and $(10946,2255,6765)$. (c) Exponents from the same fits for $0\le q\le3$. Error bars show the change upon omitting the smallest pair.}
 \label{sm:fig:critical-scaling}
\end{figure}

For the Harper quasihole, the box fits depend appreciably on the range of $b$ [Fig.~\ref{sm:fig:critical-scaling}(a)]. For both the critical quasihole and the critical hole, we therefore fix $b=\lambda$ and vary $L$ over six matched approximant sizes, averaging over boundary twists at each size, in which case we get good quality fits. The twist $\phi_x$ gives the amplitudes $c_{ja}$ of Eq.~\eqref{sm:eq:densitycoefficients} a phase upon translation by $L$ along $x$, while the transverse twist $\phi_y$ shifts the guiding centers of Eq.~\eqref{sm:eq:combinedcenters} by a fraction of their spacing,
\begin{equation}
 c_{j+N_\phi,a}=e^{i\phi_x}c_{ja},\qquad
 X_j=\frac{L}{N_\phi}\left(j+\frac{\phi_y}{2\pi}\right).
 \label{sm:eq:guidingtwists}
\end{equation}
We average over the $4\times4$ grid with $\phi_x,\phi_y\in\{\pi/4,3\pi/4,5\pi/4,7\pi/4\}$. For each twist, $\rho_{\rm filt}$ gives the cell weights $m_c$ of Eq.~\eqref{sm:eq:cellmass}. We average the logarithm of the resulting box sum and fit its dependence on $L$,
\[
 \bigg\langle\log\sum_c m_c^q\bigg\rangle_{\!\rm twists}
 =-\tau(q)\log(L/\lambda)+\text{constant}.
\]
At $b=\lambda$ each box contains one modulation cell. The inverse participation ratio (IPR) is then $Z_2(\lambda)=\sum_c m_c^2$, where $m_c$ is the fraction of the total $|\delta n|$ in cell $c$ [Eq.~\eqref{sm:eq:cellmass}]~\cite{EversMirlin2008}. The six-size fits give $\tau(2)=1.496\pm0.013$ for the quasihole and $1.431\pm0.012$ for the hole, where the errors are estimated from the change in slope upon omitting the smallest pair. Fitting the difference of the log moments for each matched pair gives $\tau_{\rm qh}(2)-\tau_{\rm h}(2)=0.065$ with a $95\%$ fit interval from $-0.031$ to $0.161$, compatible with a common limiting exponent.

\section{Single quasihole in a local trap}\label{sm:pincompute}

\subsection{Projected Gaussian potential}

A positive electron potential attracts the quasihole by favoring an electron-density deficit at the trap. We use a periodized Gaussian electron potential $v_{\rm trap}(\mathbf r)$ of peak height $U_{\rm pin}$, width $\sigma=4\ell_B$, and center $\mathbf r_0$. Its Fourier expansion is
\begin{equation}
 v_{\rm trap}(\mathbf r)=U_{\rm pin}\sum_{\mathbf k}\gamma_{\mathbf k}e^{i\mathbf k\cdot\mathbf r},\qquad
 \gamma_{\mathbf k}=\frac{2\pi\sigma^2}{A}
 e^{-\sigma^2|\mathbf k|^2/2-i\mathbf k\cdot\mathbf r_0}.
\end{equation}
This potential couples to the charge density through
\begin{equation}
 H_{\rm trap}=\int_A v_{\rm trap}(\mathbf r)\hat n(\mathbf r)\,d^2r
 =U_{\rm pin}\sum_{\mathbf k}\gamma_{\mathbf k}\rho_{\mathbf k},\qquad
 \rho_{\mathbf k}=\sum_i e^{i\mathbf k\cdot\mathbf r_i}.
\end{equation}
Using $P\rho_{\mathbf k}P=f(\mathbf k)PU_{\mathbf d_{\mathbf k}}P$ for $\mathbf k\ne0$ [Eq.~\eqref{sm:eq:scalardensity}], and subtracting the state-independent energy of the uniform electron background, gives
\begin{equation}
 H=H_{\rm qh}+U_{\rm pin}\mathcal G_\sigma,\qquad
 \mathcal G_\sigma=-\frac{\gamma_{\mathbf0}}{D}P+
 \sum_{\mathbf k\ne0}\gamma_{\mathbf k} f(\mathbf k)U_{\mathbf d_{\mathbf k}}P .
 \label{sm:gate}
\end{equation}
The zero-momentum term follows from $N_e-N_\phi/D=-1/D$. The corresponding matrix in the numerical basis of Eq.~\eqref{sm:readout} is
\begin{equation}
 (\mathcal G_\sigma)_{j'j}=-\frac{\gamma_{\mathbf0}}D\delta_{j'j}+
 \sum_{(n_x,n_y)\ne(0,0)}\gamma_{\mathbf k}\widetilde f(|\mathbf k|\ell_B)
 e^{2\pi i n_x(j-Dn_y/2)/N_\phi}\,\delta^{(N_\phi)}_{j',j-Dn_y},
 \label{sm:eq:gateentries}
\end{equation}
where $\mathbf k=(2\pi/L)(n_x,n_y)$ and $\delta^{(N_\phi)}$ compares indices modulo $N_\phi$. Equations~\eqref{sm:eq:dyn-action} and \eqref{sm:eq:gateentries} give the full $N_\phi\times N_\phi$ trapped Hamiltonian.

The trapped states satisfy
\begin{equation}
 H|\psi_a\rangle=E_a|\psi_a\rangle,\qquad E_0\le E_1\le\cdots .
 \label{sm:eq:trapeigenstates}
\end{equation}
We calculate the five lowest energies and the corresponding quasihole states. The excitation gap above the lowest three states and their equal mixture are
\begin{equation}
 \Delta_{\rm trap}=E_3-E_2,\qquad
 \rho_{\rm pin}=\frac13\sum_{a=0}^2|\psi_a\rangle\langle\psi_a| .
 \label{sm:eq:pinnedprojector}
\end{equation}
For $E_2-E_0\ll\Delta_{\rm trap}$, the lowest three states form an isolated, nearly degenerate triplet. 

\subsection{Numerical solution on large tori}

Equation~\eqref{sm:eq:trapeigenstates} can be solved directly. However, to reduce the numerical cost on large tori, we approximate only $\mathcal G_\sigma$ by retaining a finite set of orbitals centered at $\mathbf r_0$, checking that the approximation converges by increasing the number of retained trap orbitals.

Writing the bandwidth as $W_{\rm ref}=\max\operatorname{spec}H_{\rm qh}-E_\star$, we define $u=U_{\rm pin}/W_{\rm ref}$, $h_{\rm qh}=(H_{\rm qh}-E_\star)/W_{\rm ref}$, and $\varepsilon=(E-E_\star)/W_{\rm ref}$. For the unmodulated LLL quasihole, we take $W_{\rm ref}$ as the reference bandwidth of the $\alpha=1$ quasihole, as in the main text.

When the trap and bound state are much smaller than the torus, each of the three local topological sectors has the same trap spectrum~\cite{Greiter2016,WenNiu1990}. To represent the trap, we construct a basis of quasihole orbitals centered at $\mathbf r_0$ within each sector $a$. The localized state of Eq.~\eqref{sm:eq:localcolumns} provides the $m=0$ member of this basis. Its coherent-state condition [Eq.~\eqref{sm:eq:localcoherentcondition}] gives $\hat b|\psi_a^{\rm loc}\rangle=0$, where
\[
 \hat b=\frac{\hat X-x_0+i(\hat Y-y_0)}{\sqrt2\,\ell_*},\qquad
 [\hat b,\hat b^\dagger]=1.
\]
The higher orbitals are obtained by repeated application of the raising operator,
\[
 |c_{am}\rangle=\frac{(\hat b^\dagger)^m}{\sqrt{m!}}|\psi_a^{\rm loc}\rangle,
 \qquad m=0,1,\ldots .
\]
In the $X$ representation, $\hat b^\dagger=[X-x_0-\ell_*^2\partial_X+iy_0]/(\sqrt2\,\ell_*)$. Acting on the Gaussian in Eq.~\eqref{sm:eq:localcolumns} generates the Hermite polynomials through $H_0(x)=1$ and $H_{m+1}(x)=2xH_m(x)-H_m'(x)$. The normalized guiding-center amplitudes are therefore
\begin{equation}
 c_{am}(j)=\langle j|c_{am}\rangle=c^{\rm loc}_{ja}\frac{H_m((X-x_0)/\ell_*)}{\sqrt{2^m m!}}.
 \label{sm:eq:localgatecopies}
\end{equation}

This basis can represent an arbitrary local trap, whose matrix generally couples different $m$. For the circular Gaussian trap and radial form factor used here, $\mathcal G_\sigma$ preserves rotations about $\mathbf r_0$ in the plane limit and commutes with $\hat b^\dagger\hat b$. It is therefore diagonal in these orbitals, with dimensionless eigenvalues $g_m$ and potential energies $U_{\rm pin}g_m$,
\[
 \langle c_{am}|\mathcal G_\sigma|c_{bn}\rangle\simeq\delta_{ab}\delta_{mn}g_m .
\]
With $k=|\mathbf k|$ and $L_m$ the Laguerre polynomial, angular integration of the diagonal matrix element gives
\begin{equation}
 g_m=\int_0^\infty\frac{k\,dk}{2\pi}\,
 2\pi\sigma^2 e^{-\sigma^2 k^2/2}\widetilde f(k\ell_B)
 e^{-\ell_*^2 k^2/4}L_m(\ell_*^2 k^2/2).
 \label{sm:gate-orbitals}
\end{equation}
We evaluate these integrals numerically and truncate the trap at orbital index $m_{\max}$, retaining $m=0,\ldots,m_{\max}$ in each sector, checking that the retained states are orthonormal to $10^{-8}$. All retained $g_m$ are negative, so we  define $T_{j,am}=\sqrt{-g_m}\,c_{am}(j)$ which gives the truncated trap and Hamiltonian,
\begin{equation}
 \mathcal G_\sigma^{(m_{\max})}=-TT^\dagger,\qquad
 (H^{(m_{\max})}-E_\star)/W_{\rm ref}=h_{\rm qh}-uTT^\dagger .
\end{equation}

The term $H_{\rm qh}$ generally mixes these trap orbitals. With this trap approximation, the full vector of guiding-center amplitudes $c=(c_j)$ satisfies
\begin{equation}
 (h_{\rm qh}-uTT^\dagger)c=\varepsilon c.
\end{equation}
For $\varepsilon$ outside the spectrum of $h_{\rm qh}$, rearranging gives
\begin{equation}
 c=u(h_{\rm qh}-\varepsilon)^{-1}T(T^\dagger c).
\end{equation}
We therefore need only solve for $\boldsymbol v=T^\dagger c$, which has $3(m_{\max}+1)$ components. Multiplying by $T^\dagger$ gives
\begin{equation}
 uK(\varepsilon)\boldsymbol v=\boldsymbol v,\qquad
 K(\varepsilon)=T^\dagger(h_{\rm qh}-\varepsilon)^{-1}T.
 \label{sm:secular}
\end{equation}
We find the energies where an eigenvalue of $uK(\varepsilon)$ equals one, then reconstruct and normalize the full quasihole state,
\begin{equation}
 c=\frac{(h_{\rm qh}-\varepsilon)^{-1}T\boldsymbol v}
 {\bigl\|(h_{\rm qh}-\varepsilon)^{-1}T\boldsymbol v\bigr\|}.
\end{equation}
For a Harper approximant, we evaluate the inverse using the $q$ identical $p\times p$ blocks of $h_{\rm qh}$, retaining all $N_\phi$ states. 

\begin{figure}[H]
 \centering
 \includegraphics[width=\textwidth]{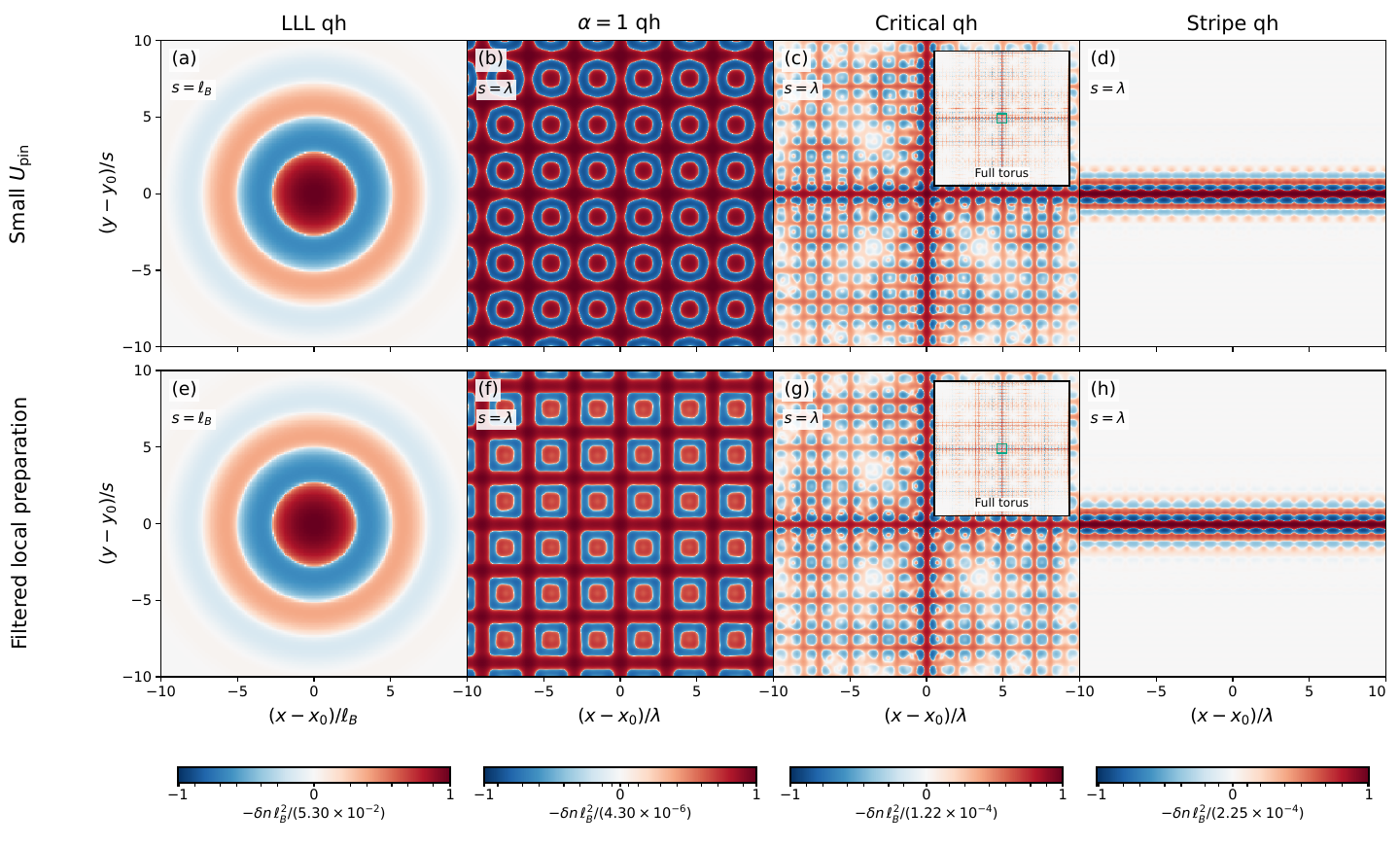}
 \caption{\textbf{Quasihole charge distributions in a weak Gaussian trap and after projection.} (a--d) Weak-trap density for the LLL, $\alpha=1$, critical and stripe quasiholes. We use $u=10^{-5}$ for $\alpha=1$ and $u=10^{-7}$ for the critical and stripe cases. (e--h) Density obtained from $\rho_{\rm filt}$ [Eq.~\eqref{sm:filter}] on the same $281\times281$ torus. The Harper cases use $\alpha=1364/281$. Each column shares a color scale between the two rows. The critical insets show the full torus.}
 \label{sm:fig:weak-filtered}
\end{figure}

We next show in Fig.~\ref{sm:fig:weak-filtered} that the same charge distributions in Fig.~2 can be obtained from a weak Gaussian trap, as claimed in the main text.

At $\alpha=1$, a local trap mixes the quasihole band minima and produces the same $3\lambda$ modulation seen in the projected density [Fig.~\ref{sm:fig:weak-filtered}(b,f)]. We also see this pattern in the trapped densities used for Fig.~3(d). At the smaller calculated values of $u$, the charge per modulation cell has maxima every three cells along both axes on both the $M=281$ and $1268$ tori. For the critical and stripe quasiholes the results also agree very well.

\subsection{Integrated charge, directional spreads and convergence}

We use the density of $\rho_{\rm pin}$ from Eq.~\eqref{sm:readout} to calculate the enclosed charge and directional spread shown in Fig.~3(b,d). Let $s_i\in[-L/2,L/2)$ be the signed shortest displacement from the trap along direction $i=x,y$. The charge inside a square of half-side $R$ is
\begin{equation}
 Q(R)=-e\int_{-R}^{R}ds_x\int_{-R}^{R}ds_y\,\delta n(\mathbf r_0+\mathbf s),\qquad Q(L/2)=e/3.
 \label{sm:charge}
\end{equation}
Each step in $Q(R)$ measures the signed charge entering across all four edges. For $\beta=1/\varphi$, with $\varphi=(1+\sqrt5)/2$, the Fibonacci numbers obey $F_n\beta\simeq F_{n-1}$. After $F_n$ hoppings the quasihole has traveled $F_n d\simeq F_{n-1}\lambda$ and samples nearly the same onsite phase. This gives the sequence of radii marked in Fig.~3(b).

The directional spread includes both the electron-density deficit and the surrounding screening rings. We take the absolute value after forming the density of the mixture,
\begin{equation}
 \bar s_i=\frac{\int_A s_i|\delta n(\mathbf r)|\,d^2r}{\int_A|\delta n(\mathbf r)|\,d^2r},\qquad
 \xi_i^2=\frac{\int_A(s_i-\bar s_i)^2|\delta n(\mathbf r)|\,d^2r}{\int_A|\delta n(\mathbf r)|\,d^2r}.
 \label{sm:width}
\end{equation}
We first integrate $|\delta n|$ along the transverse coordinate and then evaluate the directional moments. For the stripe with $C_x/C_y=1/2$, $x$ is the extended direction.

\begin{figure}[H]
 \centering
 \includegraphics[width=0.85\textwidth]{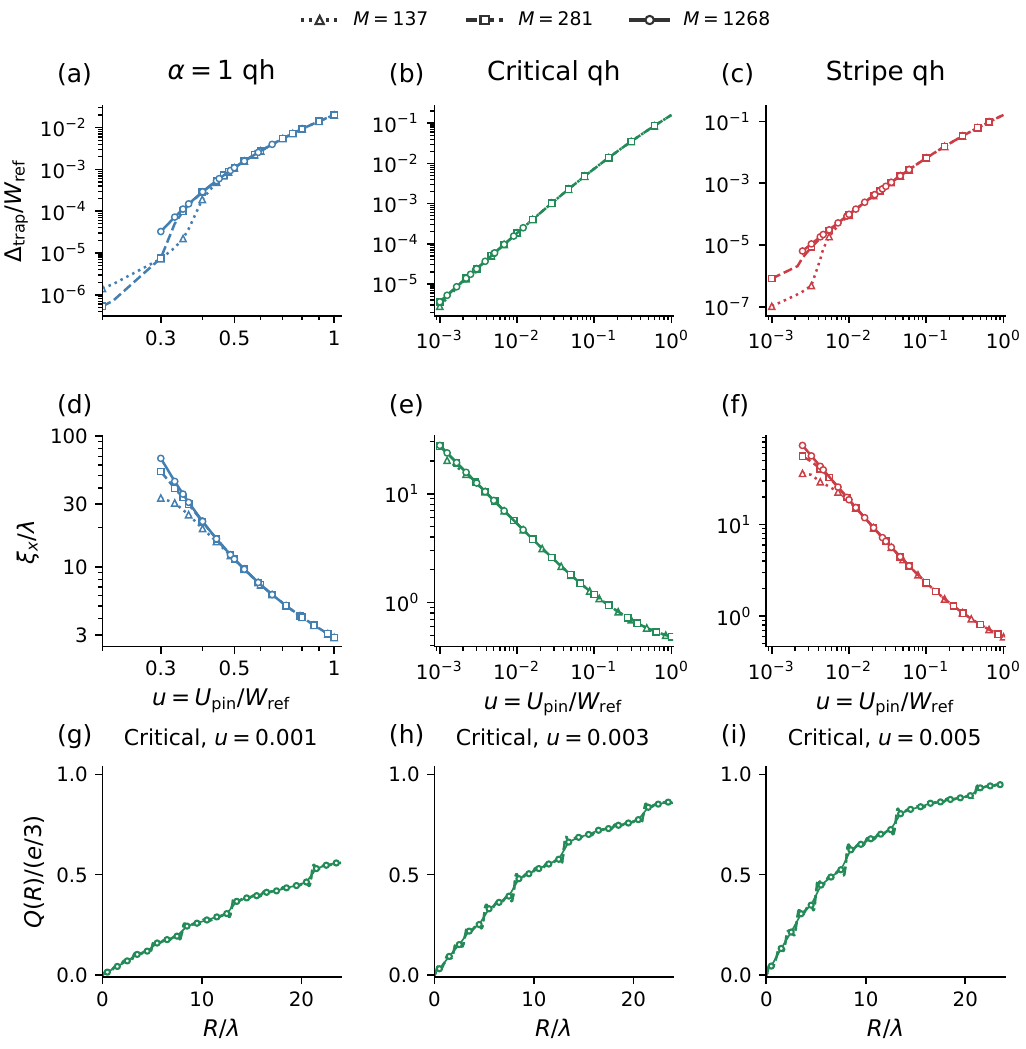}
 \caption{\textbf{System-size dependence of the trapped quasihole.} (a--c) Excitation gap and (d--f) directional width for the $\alpha=1$, critical and stripe quasiholes. (g--i) Enclosed charge for the critical quasihole at three trap strengths. The $M=1268$ charge points use squares whose edges lie on cell boundaries. Symbols show calculated points, with lines connecting them. The Harper approximants are $(p,q)=(665,137),(1364,281),(6155,1268)$ on $M=137,281,1268$ tori.}
 \label{sm:fig:trap-sizes}
\end{figure}

Figure~\ref{sm:fig:trap-sizes} compares the gap and directional width for the three approximants, showing clear convergence as the system size increases. We also verified convergence of the trapping gaps at $m_{\max}=63,79,95$ and of the charge distributions and widths at representative trap strengths.

\begin{figure}[H]
 \centering
 \includegraphics[width=\textwidth]{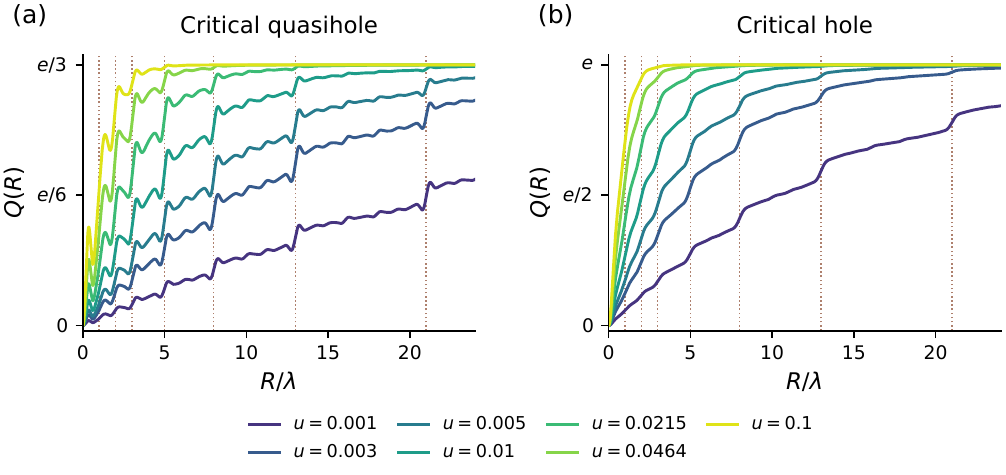}
 \caption{\textbf{Critical quasihole and hole in a Gaussian trap.} Enclosed charge for (a) the quasihole and (b) the hole, at the same $u$ and $\sigma/\lambda$. The quasihole uses $(p,q)=(1364,281)$, $M=281$ and the equal lowest-three mixture. The hole uses $(p,q)=(1364,843)$, $M=843$ and its lowest state. Their Harper frequencies are identical. Dotted lines mark $R/\lambda=1,2,3,5,8,13,21$. The total charges are $e/3$ and $e$, respectively.}
 \label{sm:fig:hole-charge}
\end{figure}

Finally, Fig.~\ref{sm:fig:hole-charge} compares the enclosed charges for the critical hole and quasihole. For the critical hole, we use the same Harper frequency and $u$ as for the quasihole, and match the trap width in units of $\lambda$. Thus $\sigma=4\ell_B$ for the quasihole corresponds to $\sigma=4\ell_B/\sqrt3$ in the hole calculation.  Both show steps near the Fibonacci radii, but the quasihole has sharper oscillations and features. 

\section{Weak trap dependence derivations}\label{sm:pintheory}

We now derive how the quasihole spectrum controls the binding energy and spatial extent for a weak trap.

\subsection{Bound-state equation}\label{sm:pin-weight}

Let $E_\star=\min\operatorname{spec}H_{\rm qh}$ be the ground energy without the local trap. To derive the weak-binding scaling, we first consider a trap acting on a single orbital $|\chi\rangle=|c_{a0}\rangle=|\psi_a^{\rm loc}\rangle$ of Eq.~\eqref{sm:eq:localgatecopies}, in one sector $a$. For this one-orbital trap, the dimensionless eigenvalue $g_0<0$ is given by Eq.~\eqref{sm:gate-orbitals}, giving $H=H_{\rm qh}+U_{\rm pin}g_0|\chi\rangle\langle\chi|$. For an eigenvalue $E<E_\star$, $H_{\rm qh}-E$ is invertible, so the eigenvalue equation gives
\begin{align}
 |\psi\rangle&=U_{\rm pin}|g_0|(H_{\rm qh}-E)^{-1}|\chi\rangle\langle\chi|\psi\rangle,\nonumber\\
 1&=U_{\rm pin}|g_0|\langle\chi|(H_{\rm qh}-E)^{-1}|\chi\rangle .
 \label{sm:eq-pin-resolvent}
\end{align}
Each solution below $E_\star$ gives a bound state proportional to $(H_{\rm qh}-E)^{-1}|\chi\rangle$~\cite{Naumis2003}.

The Hamiltonian without the trap has eigenstates $|\nu\rangle$ and energies $E_\nu$, defined by $H_{\rm qh}|\nu\rangle=E_\nu|\nu\rangle$, with minimum $E_\star=\min_\nu E_\nu$. We write $h=H_{\rm qh}-E_\star P$ for this Hamiltonian with its minimum shifted to zero, where $P$ projects onto the quasihole manifold. The binding energy is $\epsilon=E_\star-E>0$. With $\bar\epsilon=\epsilon/W_{\rm ref}$ and $u=U_{\rm pin}/W_{\rm ref}$, expanding the resolvent in these eigenstates gives
\begin{equation}
 1=U_{\rm pin}|g_0|G_\chi(\epsilon),\qquad
 G_\chi(\epsilon)=\langle\chi|(h+\epsilon)^{-1}|\chi\rangle
 =\sum_\nu\frac{|\langle\nu|\chi\rangle|^2}{E_\nu-E_\star+\epsilon}.
 \label{sm:eq-pin-measure}
\end{equation}
The weights $|\langle\nu|\chi\rangle|^2$ determine how strongly each state couples to the trap (see also Refs.~\cite{Shung1988,DufourOrso2012,WuImpurity2022}). Weak binding probes energies near the minimum because the sum must diverge as $U_{\rm pin}\to0^+$. States above any fixed energy $\Lambda>0$ contribute at most
\begin{equation}
 U_{\rm pin}|g_0|\sum_{\nu:\,E_\nu-E_\star\ge\Lambda}
 \frac{|\langle\nu|\chi\rangle|^2}{E_\nu-E_\star+\epsilon}
 \le\frac{U_{\rm pin}|g_0|}{\Lambda}\longrightarrow0 .
 \label{sm:eq-pin-highenergy}
\end{equation}

\subsection{Understanding trap dependence  for Flat LLL, commensurate band, and stripe}\label{sm:pin-regular}

In the flat LLL, $H_{\rm qh}=E_\star P$ and the Gaussian trap alone selects the eigenstates. The two lowest orbital energies are $U_{\rm pin}g_0$ and $U_{\rm pin}g_1$, each with the three local torus sectors. Thus $\Delta_{\rm trap}=U_{\rm pin}(g_1-g_0)$ and the charge profile is independent of $U_{\rm pin}>0$.

At $\alpha=1$ the quasihole can move in both directions. Near a quadratic minimum its energy in bandwidth units is $b_x k_x^2+b_y k_y^2$, with $k_i$ measured from the minimum. Let $\Lambda$ be a momentum cutoff and $e_c$ the associated energy cutoff in units of $W_{\rm ref}$. For smooth, nonzero trap overlap near the minimum, the spectral sum in Eq.~\eqref{sm:eq-pin-measure} reduces to
\begin{equation}
 \int^\Lambda\!\frac{d^2k}{(2\pi)^2}
 \frac1{b_x k_x^2+b_y k_y^2+\bar\epsilon}
 =\frac{\log(e_c/\bar\epsilon)}{4\pi\sqrt{b_xb_y}}+O(1),
\end{equation}
For a bound state much larger than the trap and modulation period, we write the spatial integral of the effective trap potential as $-U_{\rm pin}\mathcal S$, with $\mathcal S>0$. Multiplying the integral above by $u\mathcal S$ gives the bound-state equation~\cite{Simon1976}. Writing the binding energy as $\bar\epsilon\propto e^{-A/u}$, the continuum estimate $A_{\rm cont}$ and the decay lengths are
\begin{equation}
 \bar\epsilon\propto e^{-A/u},\qquad A_{\rm cont}=\frac{4\pi\sqrt{b_xb_y}}{\mathcal S},
 \qquad \xi_i\propto\sqrt{b_i/\bar\epsilon}.
 \label{sm:eq-pin-essential}
\end{equation}
Outside the trap, the decaying solution is the modified Bessel function $K_0(\sqrt{\bar\epsilon(x^2/b_x+y^2/b_y)})$. Its decay lengths give the charge widths when these are much larger than the intrinsic quasihole size.

For the guide in Fig.~3, $d=3\lambda$, $\lambda^2=2\pi\ell_B^2$, and the equal-coupling cosine band has $(E(\mathbf k)-E_\star)/W_{\rm ref}=[4-2\cos(dk_x)-2\cos(dk_y)]/8$. Thus $b_x=b_y=d^2/8$. A smooth Gaussian of width $\sigma$ couples to the integrated electron-number deficit $1/3$, giving $\mathcal S=2\pi\sigma^2/3$. At $\sigma=4\ell_B$ this estimate is
\begin{equation}
 A_{\rm cont}=\frac{4\pi(d^2/8)}{2\pi\sigma^2/3}=\frac{27\pi}{32}.
 \label{sm:eq-pin-A}
\end{equation}

For the $x$-stripe, the transverse charge profile is already confined. Assuming nonzero trap overlap and a band minimum with quadratic dispersion along $x$ and curvature $b_\parallel$, the remaining integral is one-dimensional,
\begin{equation}
 \int\frac{dk_x}{2\pi}\frac1{b_\parallel k_x^2+\bar\epsilon}
 =\frac1{2\sqrt{b_\parallel\bar\epsilon}} .
\end{equation}
Consequently $\bar\epsilon\propto u^2$. Outside the trap the wavefunction decays as $e^{-|x|\sqrt{\bar\epsilon/b_\parallel}}$, giving $\xi_x\propto u^{-1}$. Exchanging the axial harmonics interchanges $x$ and $y$.

\subsection{Understanding trap dependence for critical quasiparticle}\label{sm:pin-critical}

We recall that $E_\nu$ are the quasihole energies of $H_{\rm qh}$ without the trap and $E_\star=\min_\nu E_\nu$ is their minimum. The shifted Hamiltonian $h=H_{\rm qh}-E_\star P$ therefore has energies $E_\nu-E_\star\ge0$.

Let $\mathcal N(x)$ be the fraction of unpinned Harper states with $0\le E_\nu-E_\star\le x$. For a compatible approximant $\alpha=p/q$, the Harper period contains $p$ sites and each of the $p$ bands contains a fraction $1/p$ of the states. If $x_p$ is the energy from the minimum to the top of the lowest band, then $\mathcal N(x_p)=1/p$. The golden-mean spectral scaling $x_p/W_{\rm ref}\asymp p^{-z}$ - where  use $\asymp$ to denote upper and lower bounds by positive constant multiples - with $z\simeq2.374$~\cite{Sinha2019,Liang2024}, therefore gives
\begin{equation}
 \mathcal N(x_p)=1/p,\qquad
 \mathcal N(x)\asymp(x/W_{\rm ref})^{1/z}.
 \label{sm:eq-pin-edgecount}
\end{equation}
Extending the scaling from $x_p$ to intermediate energies assumes bounded ratios between successive scales. The exponent $z$ depends on the chosen irrational frequency~\cite{Yeo2026}.

The resolvent in Eq.~\eqref{sm:eq-pin-measure} averaged uniformly over all guiding-center orbitals is a trace,
\begin{equation}
 \overline G(\epsilon)=\lim_{N_\phi\to\infty}\frac1{N_\phi}
 \Tr(h+\epsilon)^{-1}
 =\int_{[0,\infty)}\frac{d\mathcal N(x)}{x+\epsilon}.
 \label{sm:eq-pin-trace}
\end{equation}
The integral is the thermodynamic limit of $N_\phi^{-1}\sum_\nu(E_\nu-E_\star+\epsilon)^{-1}$. Integrating by parts and rescaling $x=\epsilon y$ gives
\begin{equation}
 \overline G(\epsilon)=\int_0^\infty\frac{\mathcal N(x)}{(x+\epsilon)^2}\,dx
 \asymp W_{\rm ref}^{-1}\bar\epsilon^{1/z-1},\qquad
 \bar\epsilon=\epsilon/W_{\rm ref} .
 \label{sm:eq-pin-power}
\end{equation}
Note that this uses only the bounds in Eq.~\eqref{sm:eq-pin-edgecount}. In particular, the critical spectral measure need not have a smooth density.

To use this spectral scaling in the bound-state equation, we must check that the trap overlaps preserve the exponent. For the lowest Gaussian trap orbital, we denote its guiding-center amplitude by $\chi(X)$. From Eq.~\eqref{sm:eq:unwrappedchains}, the guiding centers on chain $a=0,\ldots,D-1$ at fixed $k_y$ are separated by the hopping distance $d=D\lambda/\alpha$. Writing their positions as $X=s+md$, with integer $m$, the chain offset is
\[
 s=\left(-D\ell_B^2k_y+a\frac{\lambda}{\alpha}\right)\bmod d,\qquad 0\le s<d.
\]
Thus $s$ depends on $k_y$ and the chain label $a$. The allowed $k_y$ values become dense in the thermodynamic limit, allowing us to treat $s$ as continuous over $[0,d)$. To obtain bounds on $G_\chi$ without cancellations, we choose the phases of the guiding-center basis as follows. At our trap center $y_0=\lambda/2$, we have $dy_0/\ell_*^2=\pi$, so the Gaussian in Eq.~\eqref{sm:eq:localcolumns} obeys
\[
 \chi(s+md)=e^{i(s-x_0)y_0/\ell_*^2}(-1)^m|\chi(s+md)|.
\]
On each infinite chain, we change the basis phases according to
\[
 |s+md\rangle\longmapsto
 e^{i(s-x_0)y_0/\ell_*^2}(-1)^m|s+md\rangle.
\]
The phase common to the whole chain cancels from the hopping matrix elements. We now use $|X\rangle$ for the basis states with these new phases, so the Gaussian coefficients are $\chi(X)=\langle X|\chi\rangle>0$. For $C_y>0$, the alternating signs make the hopping matrix elements of the shifted quasihole Hamiltonian $h$ negative,
\[
 \langle s+(m+1)d|h|s+md\rangle
 =(-1)^{m+1}C_y(-1)^m=-C_y.
\]
We evaluate the resolvent $(h+\epsilon)^{-1}$ and its expectation value $G_\chi(\epsilon)$ using these basis states.

On each chain, the resolvent matrix elements are
\[
 R(X,X';\epsilon)=\langle X|(h+\epsilon)^{-1}|X'\rangle,\qquad
 X-X'\in d\mathbb Z.
\]
Negative hopping makes these entries nonnegative, as follows from $(h+\epsilon)^{-1}=\int_0^\infty e^{-\epsilon t}e^{-th}\,dt$ and the exponential product formula. Cauchy--Schwarz for the positive operator $(h+\epsilon)^{-1}$ and the arithmetic--geometric mean inequality then give
\begin{equation}
 0\le R(X,X';\epsilon)
 \le\sqrt{R(X,X;\epsilon)R(X',X';\epsilon)}
 \le\tfrac12[R(X,X;\epsilon)+R(X',X';\epsilon)].
 \label{sm:eq-pin-positive}
\end{equation}
Since the resolvent connects only guiding centers on the same Harper chain, its expectation value in Eq.~\eqref{sm:eq-pin-measure} is explicitly
\[
 G_\chi(\epsilon)=\int_{\mathbb R}dX\sum_{n\in\mathbb Z}
 \chi(X)R(X,X+nd;\epsilon)\chi(X+nd).
\]
Every summand is nonnegative because $\chi(X)>0$ and $R(X,X';\epsilon)\ge0$. Keeping only $n=0$ therefore gives
\[
 G_\chi(\epsilon)\ge\int_{\mathbb R}\chi(X)^2R(X,X;\epsilon)\,dX.
\]
For the upper bound, we substitute the last inequality in Eq.~\eqref{sm:eq-pin-positive} into each summand,
\begin{align}
 G_\chi(\epsilon)
 &\le\frac12\int_{\mathbb R}dX\sum_n\chi(X)\chi(X+nd)\nonumber\\
 &\qquad\times\big[R(X,X;\epsilon)+R(X+nd,X+nd;\epsilon)\big]\nonumber\\
 &=\int_{\mathbb R}dX\,\chi(X)R(X,X;\epsilon)\sum_n\chi(X+nd)\nonumber\\
 &\le\left[\sup_{0\le s<d}\sum_n\chi(s+nd)\right]
 \int_{\mathbb R}\chi(X)R(X,X;\epsilon)\,dX .
 \label{sm:eq-pin-diagonalbounds}
\end{align}
where in the second step we changed the integration variable from $X$ to $X+nd$ and relabeled $n\to-n$ in one of the terms. 
The diagonal has period $\lambda$ in $X$, inherited from the onsite potential. Uniformly sampling guiding centers in the trace gives
\begin{equation}
 \overline G(\epsilon)=\frac1\lambda\int_0^\lambda R(X,X;\epsilon)\,dX .
\end{equation}
The lower and upper bounds involve the weights $\chi(X)^2$ and $\chi(X)$, respectively. Splitting these two integrals into intervals of length $\lambda$ gives
\begin{equation}
\begin{aligned}
 \int_{\mathbb R}\chi(X)^2R(X,X;\epsilon)\,dX
 &=\int_0^\lambda R(X,X;\epsilon)
 \left[\sum_m\chi(X+m\lambda)^2\right]dX,\\
 \int_{\mathbb R}\chi(X)R(X,X;\epsilon)\,dX
 &=\int_0^\lambda R(X,X;\epsilon)
 \left[\sum_m\chi(X+m\lambda)\right]dX .
\end{aligned}
\end{equation}
Each term in bracket is a continuous, strictly positive periodic Gaussian sum, so it has finite maximum and positive minimum. There are therefore positive constants $c,C$, independent of $\epsilon$, such that
\begin{equation}
 c\,\overline G(\epsilon)\le G_\chi(\epsilon)\le C\,\overline G(\epsilon),
 \qquad 0<c<C<\infty,
 \label{sm:eq-pin-gaussian}
\end{equation}

Combining Eqs.~\eqref{sm:eq-pin-measure}, \eqref{sm:eq-pin-power} and \eqref{sm:eq-pin-gaussian} yields
\begin{equation}
 G_\chi(\epsilon)\asymp W_{\rm ref}^{-1}\bar\epsilon^{1/z-1},\qquad
 \bar\epsilon\asymp u^{z/(z-1)},\qquad z/(z-1)\simeq1.73 .
 \label{sm:eq-pin-critical-binding}
\end{equation}

\subsection{Directional spread and trap excitation gap}\label{sm:pin-width-gap}

We now argue what should be the exponent governing the trap dependence of the charge density's directional spread. Given that the rms charge width $\xi_x$ in Eq.~\eqref{sm:width} measures the localization length of the bound quasihole,  the critical energy-length scaling then gives $\bar\epsilon\propto(\xi_x/\lambda)^{-z}$. Combining this with the binding-energy scaling in Eq.~\eqref{sm:eq-pin-critical-binding} gives
\begin{equation}
 \xi_x/\lambda\propto\bar\epsilon^{-1/z}
 \propto u^{-1/(z-1)}\simeq u^{-0.73}.
\end{equation}
This predicted scaling is compatible with the numerical results in Fig.~3(d).

The binding energy $\epsilon$ measures the energy separation between the lowest bound triplet and the minimum $E_\star$ of the spectrum without the trap. If all higher-energy states are unbound, their threshold is $E_\star$ in the thermodynamic limit, so the excitation gap of Eq.~\eqref{sm:eq:pinnedprojector} equals $\epsilon$. A Gaussian trap can also support higher-energy bound states. The excitation gap then measures the separation from the lowest triplet to the lowest-energy bound state outside that triplet. It follows the binding-energy power law when this separation remains comparable to $\epsilon$, which is supported by the numerical results in Fig.~3(c).

\subsection{Weak binding at a typical irrational frequency}\label{sm:pin-typical}

The power laws above refer to the golden-mean frequency. For typical irrational frequencies, Yeo and Crowley~\cite{Yeo2026} obtain a different scaling (although practically it should still be very close to a power law for experimentally accessible system sizes). Their renormalization-group analysis repeatedly projects the Harper Hamiltonian onto its lowest spectral cluster and rescales the resulting model.

If the lowest cluster has energy width $x$, projecting onto it retains a fraction $\mathcal N(x)$ of the states. The spacing between sites in the projected chain is then $d/\mathcal N(x)$, where $d=D\lambda/\alpha$ is the spacing in the original chain [Eq.~\eqref{sm:eq:unwrappedchains}]. Yeo and Crowley derive a relation between this increase in spacing and the decrease in bandwidth. Their result gives the fraction of states within energy $x$ of the minimum~\cite{Yeo2026},
\begin{equation}
 \ln[1/\mathcal N(x)]\sim
 \frac{\ln(W_{\rm ref}/x)}{\zeta\ln\ln(W_{\rm ref}/x)},\qquad
 x\to0^+,\qquad \zeta=\frac{48G_{\rm Cat}}{\pi^3}\simeq1.418 ,
 \label{sm:eq-pin-typical-count}
\end{equation}
where $G_{\rm Cat}$ is Catalan's constant. Note however that individual renormalization steps can fluctuate strongly for general irrational $\beta=D/\alpha$.

We will now estimate the binding energy $\epsilon=E_\star-E_0$ using $\mathcal N(x)$, where $E_0$ is the energy of the lowest trapped level and $E_\star$ is the minimum of the untrapped spectrum. An untrapped level at $E_\star+x$ lies $x+\epsilon$ above $E_0$. This energy difference gives the denominator in the bound-state equation~\eqref{sm:eq-pin-measure}. For the lowest Gaussian trap orbital, Eq.~\eqref{sm:eq-pin-gaussian} bounds the sum in that equation by constant multiples of the average over the untrapped spectrum. Rewriting this average in terms of $\mathcal N(x)$ [Eq.~\eqref{sm:eq-pin-trace}] gives
\begin{equation}
 \frac{\bar\epsilon}{u}\asymp\epsilon\,\overline G(\epsilon)
 =\int_{[0,\infty)}\frac{\epsilon}{x+\epsilon}\,d\mathcal N(x).
 \label{sm:eq-pin-typical-trace}
\end{equation}
where $\bar\epsilon=\epsilon/W_{\rm ref}$ and $u=U_{\rm pin}/W_{\rm ref}$. For $0\le x\le\epsilon$, the factor $\epsilon/(x+\epsilon)$ is at least $1/2$, so this part of the integral is at least $\mathcal N(\epsilon)/2$. For an upper bound we split the integral at $x_c\ge\epsilon$. Below $x_c$, the factor $\epsilon/(x+\epsilon)$ is at most one, giving a contribution of at most $\mathcal N(x_c)$. Above $x_c$, it is at most $\epsilon/x_c$. Since $\mathcal N(\infty)=1$, this also bounds the integral above $x_c$. Choosing $x_c$ so that $\epsilon/x_c=\mathcal N(\epsilon)$ gives
\begin{equation}
 \tfrac12\mathcal N(\epsilon)\le\epsilon\,\overline G(\epsilon)
 \le\mathcal N(x_c)+\mathcal N(\epsilon)\le 2\mathcal N(x_c),
 \qquad x_c=\frac{\epsilon}{\mathcal N(\epsilon)} .
 \label{sm:eq-pin-typical-bounds}
\end{equation}

The two bounds have the same leading logarithm. Indeed, by Eq.~\eqref{sm:eq-pin-typical-count}, $\ln[1/\mathcal N(\epsilon)]$ is smaller than $\ln(W_{\rm ref}/\epsilon)$ by a factor growing as $\zeta\ln\ln(W_{\rm ref}/\epsilon)$. Hence
\[
 \ln(W_{\rm ref}/x_c)=\ln(W_{\rm ref}/\epsilon)-\ln[1/\mathcal N(\epsilon)]
 \sim\ln(W_{\rm ref}/\epsilon).
\]
Applying Eq.~\eqref{sm:eq-pin-typical-count} at $x_c$ and $\epsilon$ then gives $\ln[1/\mathcal N(x_c)]\sim\ln[1/\mathcal N(\epsilon)]$. Taking logarithms in Eqs.~\eqref{sm:eq-pin-typical-trace} and \eqref{sm:eq-pin-typical-bounds} yields
\[
 \ln(u/\bar\epsilon)\sim\ln[1/\mathcal N(\epsilon)]
 \sim\frac{\ln(1/\bar\epsilon)}{\zeta\ln\ln(1/\bar\epsilon)} .
\]

To express the binding energy in terms of the trap strength, we use $\ln(1/u)=\ln(1/\bar\epsilon)-\ln(u/\bar\epsilon)$. The second term is smaller than the first by a factor that diverges as $u\to0^+$, so $\ln(1/\bar\epsilon)\sim\ln(1/u)$. Solving for $\bar\epsilon$ to this accuracy gives
\begin{equation}
 \bar\epsilon=u\exp\!\left[-\frac{\ln(1/u)}{\zeta\ln\ln(1/u)}
 \bigl(1+o(1)\bigr)\right]
 =u^{\,1+\frac{1+o(1)}{\zeta\ln\ln(1/u)}},\qquad u\to0^+ .
 \label{sm:eq-pin-typical-binding}
\end{equation}
When the excitation gap $\Delta_{\rm trap}$ above the three nearly degenerate bound states stays comparable to $E_\star-E_0$ (Sec.~\ref{sm:pin-width-gap}), $\Delta_{\rm trap}/W_{\rm ref}$ follows the same leading logarithmic law.

\section{Quasihole dynamics}\label{sm:dynamics}

\subsection{Hamiltonian and initial state}\label{sm:dynprep}

To calculate the dynamics in Fig.~4, we evolve the equal mixture $\rho_{\rm loc}$ of the three localized Laughlin quasihole states in Eq.~\eqref{sm:eq:localcolumns} under $H_{\rm qh}$ [Eq.~\eqref{sm:eq:dyn-action}]. The trap is absent during this evolution, and the initial state is not projected onto the ground states. For each dispersive case we use
\begin{equation}
 W_{\rm ref}=\max\operatorname{spec} H_{\rm qh}-\min\operatorname{spec}H_{\rm qh},\qquad \tau=tW_{\rm ref}/\hbar .
 \label{sm:eq:dyn-clock}
\end{equation}
In the unmodulated LLL, $H_{\rm qh}$ is constant within the quasihole manifold, so the charge profile of any state within this manifold remains stationary.

We evolve the three localized states separately, with initial amplitudes $c_{ja}(0)=c^{\rm loc}_{ja}$ and fixed weights $w_a=1/3$. For a time step $\Delta\tau$,
\begin{align}
 c_{ja}(\tau+\Delta\tau)&=\sum_{j'}
 \big[e^{-i\Delta\tau H_{\rm qh}/W_{\rm ref}}\big]_{jj'}c_{j'a}(\tau),\nonumber\\
 \rho(\tau)&=\frac13\sum_{a=0}^2|\psi_a(\tau)\rangle\langle\psi_a(\tau)|,
 \qquad |\psi_a(\tau)\rangle=\sum_j c_{ja}(\tau)|j\rangle .
 \label{sm:eq:dyn-rho}
\end{align}
The commensurate and critical cases use $C_x=1$, and the two stripe orientations use $C_x=1/2$ and $2$ (with $C_y=1$). We propagate using a scaled Taylor expansion and sample $\tau=0,24$ and $\tau=2^{n/3}$ for $n=0,\ldots,24$. We require the overlaps $\langle\psi_a(\tau)|\psi_b(\tau)\rangle$ to remain within $3\times10^{-10}$ of their initial values, and the mean energy $\sum_a\langle\psi_a(\tau)|H_{\rm qh}|\psi_a(\tau)\rangle/(3W_{\rm ref})$ within $10^{-10}$. Figure~4 uses $M=281$, with $p=1364$ for the Harper cases.

\subsection{Charge distributions and directional spreading}\label{sm:dynreadout}

\begin{figure}[H]
 \centering
 \includegraphics[width=0.78\textwidth]{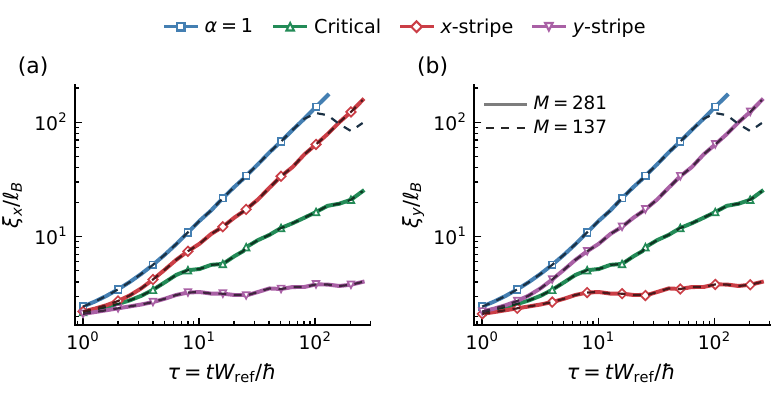}
 \caption{\textbf{System-size convergence of the quasihole dynamics.} (a,b) Directional widths in Fig.~4(c,d) for $M=281$ (solid) and $137$ (dashed). For the critical and stripe quasiholes the corresponding fluxes are $\alpha=1364/281$ (solid) and $665/137$ (dashed).}
 \label{sm:fig:dynamics-sizes}
\end{figure}

Figure~\ref{sm:fig:dynamics-sizes} compares the directional widths of Fig.~4(c,d) for $M=137$ and $281$. We calculate $\delta n(\mathbf r,t)$ from the three evolved states using Eq.~\eqref{sm:readout} and take the widths of $|\delta n(\mathbf r,t)|$ using Eq.~\eqref{sm:width}. At $\alpha=1$ the quasihole spreads ballistically along both axes, as a localized state in a dispersive Bloch band contains components with different group velocities. The stripe quasihole spreads ballistically only along its extended direction. At criticality the widths grow approximately as $\sqrt{t}$ along both axes. The critical and stripe widths agree within $0.02\%$ between sizes over the times shown. At $\alpha=1$ they agree within $0.31\%$ up to $\tau\simeq81$. At later times the charge reaches the boundary of the smaller torus.

\begin{figure}[!ht]
 \centering
 \includegraphics[width=0.80\textwidth]{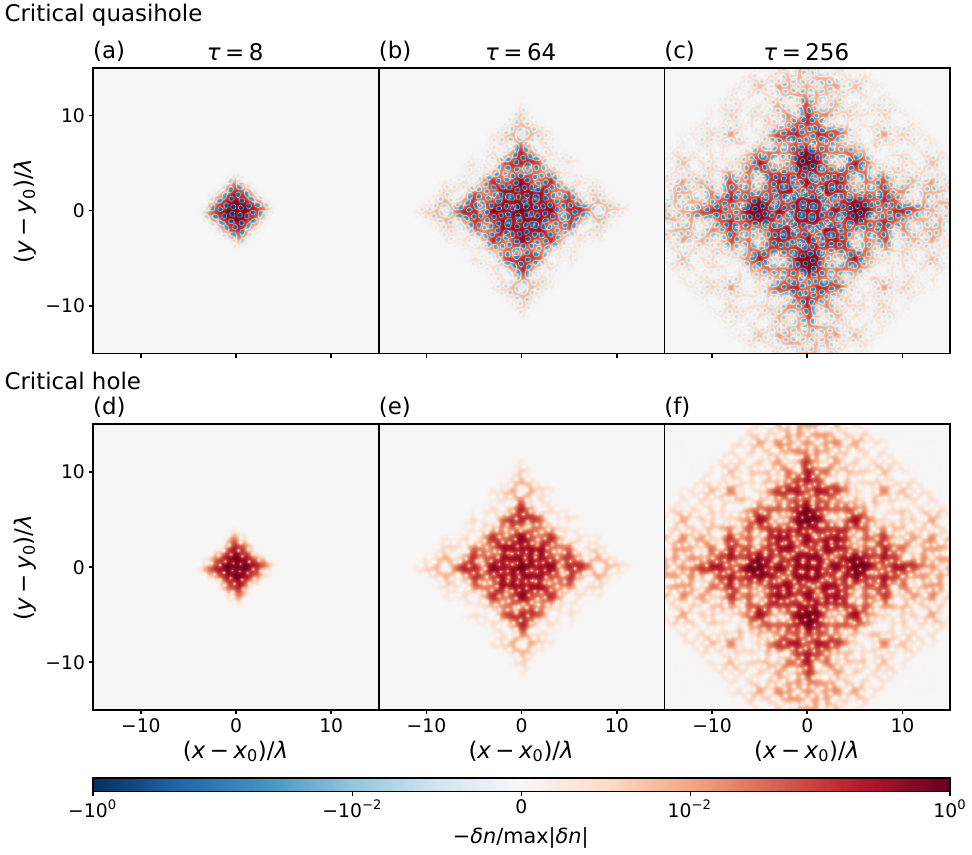}
 \caption{\textbf{Critical quasihole and hole dynamics.} Charge profiles at $\tau=8,64,256$ for the quasihole at $\alpha=1364/281$, $M=281$ (top), and the hole at $\alpha=1364/843$, $M=843$ (bottom). Each map shows $-\delta n/\max|\delta n|$ within $15\lambda$ of the initial center along each axis.}
 \label{sm:fig:hole-dynamics}
\end{figure}

At the same Harper frequency, both the critical hole and the quasihole spread over a hierarchy of distances [Fig.~\ref{sm:fig:hole-dynamics}]. The hole produces a density deficit throughout, while screening around the quasihole also gives regions of excess electron density.

\subsection{Dynamics at the Harper critical point}\label{sm:criticalspreading}

To understand the $\sqrt{t}$ growth, let us consider propagation over one Harper period for a sequence of rational approximants to $\alpha=3\varphi$. At $C_x=C_y$, each approximant $\alpha=p/q$ has $p$ subbands. Their widths $\delta E_j$, measured over both Bloch momenta and excluding the gaps, sum to order $|C_y|/p$~\cite{LastWilkinson1992,Last1994,JitomirskayaKonstantinovKrasovsky2022}. The initially localized quasihole overlaps with states across the spectrum, motivating the use of the mean width $\overline{\delta E}\sim |C_y|/p^2$ to estimate its spreading.

One period spans $pd$, where $d$ is the quasihole hopping distance. A subband disperses over a momentum interval of order $1/(pd)$, so its group velocity is of order $pd\,\delta E_j/\hbar$. Using the mean width gives a time $t_p\sim\hbar/\overline{\delta E}$ to travel one period. Thus
\begin{equation}
 t_p\sim\frac{\hbar p^2}{|C_y|},\qquad
 \xi(t_p)\sim pd\sim d\sqrt{|C_y|t_p/\hbar}.
\end{equation}
Comparing one period of successively larger approximants gives the estimate $\xi_x,\xi_y\propto\sqrt{t}$ in the irrational limit, consistent with Fig.~4(c,d) and with studies of critical Harper wavepackets~\cite{Piechon1996,RudingerPiechon1997,VidalMosseri2004,Purkayastha2018}. At fixed rational flux a wavepacket can propagate ballistically across many identical periods.

\SMbibliography{anyon_refs,harper_refs,main_refs,supplement_refs}